\documentclass[times,twocolumn,final]{elsarticle}
\usepackage{cnf}
\usepackage{framed,multirow}

\usepackage[version=4]{mhchem}
\usepackage{amssymb}
\usepackage{latexsym}
\usepackage{amsmath}
\usepackage{caption}
\usepackage{graphicx}
\usepackage{latexsym}
\usepackage{times}
\usepackage{siunitx}
\usepackage{mathtools}
\usepackage{chemformula}
\usepackage[pagewise]{lineno}
\usepackage{comment}
\usepackage{booktabs}
\usepackage{stfloats} % allows [b] placement of two-column figures
\usepackage{newtxtext}
\usepackage{newtxmath}
\usepackage{url}
\usepackage{xcolor}
\newcommand{\rone}[1]{#1}  % changes in response to Reviewer 1
\newcommand{\rtwo}[1]{#1} % changes in response to Reviewer 2
\usepackage{booktabs}
\definecolor{newcolor}{rgb}{.8,.349,.1}

\usepackage{hyperref}

\journal{Combustion and Flame}

\begin{document}

\verso{Tian et al.}

\begin{frontmatter}

\title{Experimental investigation of rate-limiting mechanisms in high-temperature combustion of millimetre-sized iron particles}

\tnotetext[tnote1]{Corresponding author}

\author[1]{Wenjiang \snm{Tian}}
\author[1]{Pau \snm{Pascual Rovira}}
\author[1]{Yuriy \snm{Shoshin}}
\author[1]{Viktor \snm{Kornilov}}
\author[1,2]{XiaoCheng \snm{Mi}\corref{cor1}}

\cortext[cor1]{Corresponding author}

\emailauthor{x.c.mi@tue.nl}{XiaoCheng Mi}

\address[1]{Power and Flow Section, Department of Mechanical Engineering, Eindhoven University of Technology, Eindhoven, The Netherlands}

\address[2]{Eindhoven Institute of Renewable Energy Systems (EIRES), Eindhoven University of Technology, Eindhoven, The Netherlands}

\begin{abstract}
%%%
Iron is a promising recyclable metal fuel for carbon-free heat and power generation. However, the rate-limiting mechanism governing liquid-phase iron particle combustion remains uncertain and requires further experimental investigation. In this study, millimetre-sized iron particles were combusted at a nearly constant particle temperature close to the iron melting point to investigate the rate-limiting mechanism of high-temperature oxidation. Individual particles were combusted under the same conditions but quenched with nitrogen at different prescribed times, allowing the mass gain and internal microstructure to be characterized at different oxidation stages. Comparison of the measured mass gain with theoretical predictions, together with the observed microstructural evolution, provided experimental evidence for the dominant rate-limiting mechanism. The results demonstrate that the oxidation of tungsten (W)-supported iron particles remained in good agreement with the external mass-transport-limited oxidation-rate model incorporating Stefan-flow effects throughout the near-isothermal combustion regime until the iron core was \rtwo{nearly} consumed. \rtwo{Based on this result, a transition condition between external oxygen transport and internal transport through the oxide shell was derived. The particle size enters this condition only through the Sherwood number, and a transition to internal transport control is not expected for micrometre-sized particles at the same temperature and at oxygen concentrations up to at least 33~vol.\%. Internal transport is likely faster at higher temperatures, which makes such a transition even less likely there.} \rone{Surface chemisorption, evaporation, and uncertainties in the measured particle temperature are not investigated in the present experiments and may contribute to the discrepancies between measured and predicted temperatures of micrometre-sized particles at elevated oxygen concentrations.} 
%%%%
\end{abstract}


\end{frontmatter}

\section*{Novelty and significance statement}
Persistent discrepancies between experimentally measured and numerically predicted particle temperature histories indicate that the rate-limiting mechanism governing high-temperature liquid-phase oxidation of micrometre-sized iron particles remains incompletely understood. Using millimetre-sized iron particles, this work achieves a nearly constant particle temperature close to the iron melting point during combustion, enabling controlled quenching at different oxidation stages for subsequent mass-gain measurements and cross-sectional microstructural characterization, thereby establishing a direct link between the oxidation rate and internal microstructural evolution. The resulting experimental evidence supports the hypothesis that external oxygen transport is the dominant rate-limiting mechanism until the iron core is \rtwo{nearly} consumed in millimetre-sized particles. \rtwo{A transition condition between external oxygen transport and internal transport through the oxide shell is further derived. It shows that internal transport is unlikely to become rate-limiting for micrometre-sized particles or at higher temperatures, and thereby narrows the possible causes of the discrepancies reported for micrometre-sized particles to factors not investigated in the present experiments, such as surface chemisorption, evaporation, and uncertainties in the measured particle temperature.}

%% main text

\section{Introduction}
\label{sec1}

Iron powder is a promising recyclable energy carrier for carbon-free heat and power generation~\cite{bergthorson2015direct}. During combustion, iron powder releases heat by oxidizing to iron oxides, and the oxides can in principle be reduced back to iron using renewable energy~\cite{bergthorson2018recyclable}. This circular iron-power concept makes iron attractive for dense energy storage and high-temperature applications. To realize its practical potential and enable reliable prediction of its combustion behaviour, a detailed understanding of the combustion mechanisms of individual iron particles is required. 

Recent experimental studies have substantially advanced the understanding of single-particle iron combustion by investigating ignition~\cite{abdallah2024iron,cen2025detailed,cen2025surface}, temperature evolution~\cite{hameete2024particle,xu2024phase,panahi2023combustion,ning2022temperature}, burning time~\cite{ning2021burn,li2022ignition}, and oxidation progress under different particle sizes and oxygen concentrations~\cite{ning2024temperature,thijs2024temperature,ning2024experimental}. Collectively, these studies indicate that iron particle combustion proceeds through three successive stages: (i) ignition and solid-phase oxidation, (ii) liquid-phase oxidation, during which the particle temperature rises to its maximum, and (iii) reactive cooling accompanied by continued oxidation.

Models describing the first and third combustion stages have achieved good quantitative agreement with experimental observations. For the solid-phase stage, Mi et al.~\cite{mi2022quantitative} developed a single-particle model incorporating solid-state oxidation kinetics and oxide-scale growth, accurately predicting ignition temperatures and the transition from kinetically controlled oxidation to externally transport-controlled combustion. The predicted transition was later validated experimentally by Cen et al.~\cite{cen2026experimental} using high-speed pyrometry and inline holography.  Likewise, reactive-cooling models developed by Mich et al.~\cite{mich2024modeling} and later simplified by Ning et al.~\cite{ning2025novel}, which assume thermodynamic equilibrium of the liquid Fe/O system based on the Fe--O phase diagram, successfully reproduce the measured temperature histories during the cooling stage under a range of experimental conditions~\cite{hameete2024particle,ning2024size,panahi2023combustion}.

During the second combustion stage (i.e., the liquid-phase oxidation stage up to the peak particle temperature), combustion models assuming external oxygen transport as the sole rate-limiting mechanism~\cite{thijs2024temperature} generally reproduce combustion behaviour in air and at lower oxygen concentrations~\cite{hameete2024particle,thijs2024temperature}. However, Fujinawa et al.~\cite{fujinawa2023combustion} and Thijs et al.~\cite{thijs2025internal} showed that external-transport-limited combustion models systematically overpredict oxidation rates and particle peak temperatures at oxygen concentrations above approximately 26 vol.\%, based on comparisons with the experimental data of Panahi et al.~\cite{panahi2023combustion} and Ning et al.~\cite{thijs2024temperature}. These discrepancies may arise from several sources under oxygen-rich conditions: (i) external oxygen transport may not be the sole rate-limiting mechanism, with internal diffusion or surface chemisorption becoming important; (ii) the external oxygen transport rate may be inaccurately predicted due to the neglect or oversimplification of \rone{evaporation,} gas-phase oxidation reactions, \rone{and} nanoparticle formation; and (iii) uncertainties or systematic errors in particle-temperature measurements may cause the measured temperatures to deviate from the model predictions.

\rtwo{To assess the first possibility, Thijs et al.~\cite{thijs2025internal} developed a detailed core--shell model that resolved the gas-phase boundary layer together with finite-rate oxygen transport through the liquid oxide shell. In their model, internal transport became rate-limiting at elevated oxygen concentrations and restricted the maximum particle temperature, which improved the agreement with the measured peak temperatures. However, the heating rate before the peak was still overestimated, so that the origin of the discrepancies remained unclear.}  Meanwhile, uncertainties in particle-temperature measurements may further complicate model--experiment comparisons, particularly under oxygen-rich conditions where increased nanoparticle formation can interfere with optical temperature measurements~\cite{li2026critical}. Therefore, distinguishing among the potential sources of discrepancy requires experimental evidence beyond particle-temperature measurements alone.

Although micrometre-sized particles are directly relevant to practical iron combustion, their small size and short combustion times make it challenging to perform \textit{in situ} optical diagnostics and controlled quenching at well-defined stages of combustion. In contrast, millimetre-sized particles extend both the temporal and spatial scales of combustion, enabling synchronized optical diagnostics, controlled quenching, and mass-gain measurements. By appropriately selecting the particle diameter, oxygen concentration, and suspension-wire diameter, a near-isothermal oxidation process can be maintained in which heat release approximately balances heat loss, allowing transient particle structures to be directly correlated with combustion temperature and oxidation rate. Consequently, millimetre-sized particles provide a unique experimental platform for studying the rate-limiting mechanism governing high-temperature iron particle oxidation.

In this study, individual millimetre-sized iron particles were oxidized at a nearly constant temperature close to the iron melting point. Two-colour pyrometry, controlled quenching, mass-gain measurements, and cross-sectional characterization were combined to directly correlate oxidation stage with the evolution of the internal particle structure. The measured oxygen uptake was compared with an external mass-transport-limited oxidation-rate model incorporating the effects of Stefan flow, while the corresponding quenched microstructures helped to explain the governing oxidation mechanism. \rtwo{Finally, flux balance analysis is used to assess transport through the liquid oxide shell based on the measurements and to clarify the assumptions required to generalize the findings to other conditions. Mechanisms that are not investigated in the present experiments are also discussed. } 
 
\section{Experimental setup and methodology}
\begin{figure*}[b!]
\centering
\includegraphics[width=0.8\textwidth]{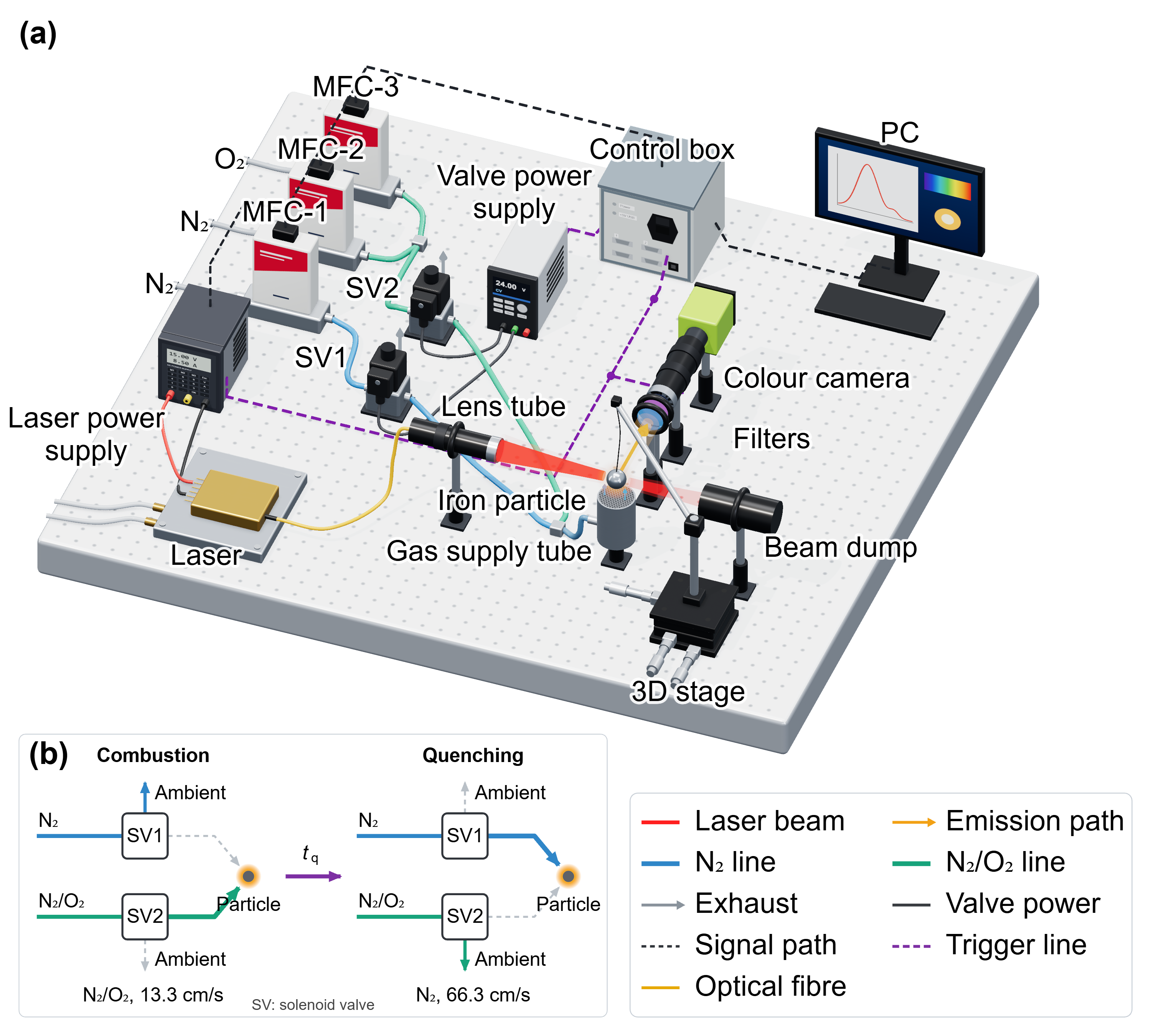}
\caption{\footnotesize Schematic of the iron particle combustion and quenching setup. \rtwo{(a) Particle suspension, laser ignition, optical imaging, gas delivery, and control units. (b) Gas flow paths before and after the quench trigger time, $t_\mathrm{q}$. During combustion, solenoid valve SV2 directs the \ce{O2}/\ce{N2} mixture to the particle and SV1 vents \ce{N2} to the ambient; at $t_\mathrm{q}$, both valves are switched simultaneously, so that \ce{N2} is directed to the particle and the \ce{O2}/\ce{N2} mixture is vented.}}
\label{Setup}
\end{figure*}
To experimentally investigate the rate-limiting mechanism of high-temperature iron oxidation, a dedicated single-particle setup (Fig.~\ref{Setup}) was developed to enable controlled combustion, time-resolved optical diagnostics, and rapid quenching at prescribed stages of oxidation. Individual iron particles were first laser-ignited in a controlled \ce{O2}/\ce{N2} atmosphere to achieve a nearly constant particle temperature during combustion, while the particle temperature and diameter evolution were recorded. The experiments were then repeated under the same combustion conditions, with rapid \ce{N2} quenching applied at prescribed times to preserve the particles at different oxidation stages for subsequent mass-gain measurements and cross-sectional microstructural characterization. The measured near-constant particle temperature, together with the experimental gas conditions, was used to calculate the theoretical oxygen uptake under the assumption of external oxygen transport control. The predicted mass gain was then compared with the experimental measurements, while the quenched microstructure provided complementary information on the evolution of the iron core and oxide shell. 

\subsection{Materials and preparation of iron particles}
Spherical iron particles were fabricated from high-purity iron foil (Thermo Scientific Alfa Aesar, \SI{0.127}{\milli\meter} thick). \rtwo{According to the supplier's certificate of analysis, the foil contains 99.8\% Fe, with 1700~ppm Mn, 130~ppm S, 100~ppm P, and less than 20~ppm C.} The foil was punched into circular discs with a diameter of approximately \SI{3.15}{\milli\meter}, subsequently folded, and mechanically attached to the tip of a suspension wire. The mass of each foil piece was measured using a precision balance and found to be $7.8 \pm 0.1$ \si{\milli\gram}, demonstrating good reproducibility of the initial particle volume prior to melting.
The attached foil pieces were then melted in nitrogen using a laser power of  \SI{64}{\watt} for \SI{1}{\second}, where surface tension reshaped the molten iron into spherical particles that remained supported on the suspension wire.  The resulting iron spheres exhibited an average diameter of $1.24 \pm 0.01$ \si{\milli\meter}.

\subsection{Experimental setup for combustion and quenching of millimetre-sized iron particles}

The experimental setup for millimetre-sized iron particle combustion and quenching is shown schematically in Fig.~\ref{Setup}. It consisted of a particle suspension assembly, a fibre-coupled laser ignition system, a gas delivery and switching unit, a colour-camera imaging system, and a LabVIEW-based control system that synchronized laser heating, image acquisition, and gas switching.

\subsubsection{Particle suspension and laser ignition}
Individual iron particles were supported using two different types of wire: thoriated tungsten (W 99\%/Th 1\%, \SI{0.1}{\milli\meter} diameter; Goodfellow) and platinum-rhodium (Pt 94\%/Rh 6\%, \SI{0.1}{\milli\meter} diameter; Shanghai Tankii Alloy Co., Ltd.). Particles suspended on these wires are hereafter referred to as W-supported particles and Pt/Rh-supported particles, respectively. The wire-particle assembly was mounted on a three-axis positioner to align the particle with the laser focus and the imaging field of view.

Ignition was achieved using a \SI{75}{\watt} infrared diode laser module (Changguang Rays Technology Co., Ltd.) operated at $\SI{915}{\nano\meter} \pm \SI{10}{\nano\meter}$. The module was coupled to a \SI{105}{\micro\meter}-core optical fibre and combined with focusing optics and an integrated \SI{1}{\milli\watt}, \SI{650}{\nano\meter} aiming laser, while a separate beam dump was used to terminate the transmitted laser beam. For the ignition experiments, the particle was positioned at the centre of the laser spot. The spot diameter was approximately \SI{1.8}{\milli\meter}, sufficiently larger than the particle diameter to ensure that the entire particle projection was within the illuminated region, thereby reducing spatial non-uniformity in laser heating. All experiments were performed with a laser power of \SI{64}{\watt}. The heating duration was approximately \SIrange{0.41}{0.42}{\second}.

\subsubsection{Optical imaging and diagnostic methods}

The iron particle combustion process was recorded using a colour camera (GO-5100C, JAI, Denmark) equipped with a \SI{155}{\milli\meter} $0.7\times$--$4.5\times$ zoom lens. At the fixed magnification used throughout the experiments, spatial calibration yielded an object-plane magnification of approximately \SI{2.5}{\micro\meter} per pixel. Images were acquired at 50 frames per second with an exposure time of \SI{2}{\milli\second}.

Particle diameters were determined from the calibrated image sequences as volume-equivalent spherical diameters, \(d_{\mathrm{p}}\), using a contour-based image-processing procedure. Details are provided in Section~S1 of the Supplementary Material.

Particle temperature was measured using the previously developed two-colour imaging pyrometry method~\cite{tian2026spatiotemporal}. A tri-band bandpass filter (\SIlist{457;530;628}{\nano\meter}) together with a BG38 filter was mounted in front of the camera to suppress spectral cross-talk and improve the signal-to-noise ratio. During the near-isothermal combustion stage, the particle surface is covered entirely by iron oxide; therefore, the spectral emissivity of liquid iron oxide reported in Ref.~\cite{tian2026spatiotemporal} was adopted for temperature reconstruction. Details of the pyrometry method, calibration procedure, and uncertainty analysis are available in Ref.~\cite{tian2026spatiotemporal}.
\rone{The temperature was evaluated from the green-to-red (G/R) channel ratio, which has the highest signal-to-noise ratio among the three available channel ratios. The temperatures evaluated from the B/R and B/G ratios agree with the G/R-based temperature within \SI{2}{\kelvin} and \SI{8}{\kelvin} on average, respectively (Section~S7 of the Supplementary Material).}

\subsubsection{Gas delivery and quenching protocol}

The gas delivery system consisted of a stainless steel tube with an inner diameter of \SI{4}{\centi\meter}, three mass flow controllers, and two \rtwo{3/2-way} solenoid valves \rtwo{(SV1 and SV2 in Fig.~\ref{Setup}; EVT317, SMC; \SI{24}{\volt} DC)}. A stainless steel honeycomb and nickel foam were installed inside the nozzle tube to improve the outlet flow uniformity. One mass flow controller supplied nitrogen for particle melting and quenching, while the other two supplied oxygen and nitrogen to prepare the combustion atmosphere. All components were connected using \SI{6}{\milli\meter} pneumatic tubing. \rtwo{The outlet lines of the two valves were joined by a tee upstream of the single inlet of the stainless steel tube.}

The system was operated in three modes: particle melting in \ch{N2}, particle combustion in controlled \ch{O2}/\ch{N2} atmospheres, and particle quenching using \ch{N2}. During combustion, the oxidizing-gas velocity at the particle position was approximately \SI{13.3}{\centi\meter\per\second}. During iron-foil melting and particle quenching, nitrogen was supplied at approximately \SI{66.3}{\centi\meter\per\second}.

For quenching experiments, particles were initially burned in the oxidizing gas stream. At the prescribed quench trigger time, both solenoid valves were actuated simultaneously, terminating the oxidizing gas supply to the particle while redirecting a high-velocity nitrogen stream toward it. \rtwo{During combustion, SV1 vented the nitrogen stream to the ambient; at the trigger time, SV2 vented the \ce{O2}/\ce{N2} mixture, and SV1 directed the nitrogen to the particle (Fig.~\ref{Setup}b).} Rapid replacement of the oxidizing atmosphere by nitrogen suppressed further oxidation and rapidly cooled the particle, thereby preserving its oxidation state and internal structure at the selected quench time. Using two solenoid valves rather than changing the mass-flow-controller setpoints minimized the switching time and\rtwo{, because both streams flowed continuously,} prevented pressure buildup in the gas lines during flow switching.

The quench timing was defined relative to the onset of laser heating. The dominant delay between the trigger signal and the arrival of the nitrogen stream at the particle resulted from the gas transit time between the valve outlet and the particle. Based on the gas flow velocity and the flow-path length, this delay was estimated to be approximately \SI{0.1}{\second}. The estimate was independently confirmed by imaging and pyrometry\rtwo{, which show that cooling starts \SI{0.1}{\second} after the trigger and proceeds at approximately \SI{460}{\kelvin\per\second} (Section~S8 of the Supplementary Material)}. Consequently, the effective quench moment was approximately \SI{0.1}{\second} later than the prescribed quench trigger time, i.e.,
$t_\mathrm{q,eff}\approx t_\mathrm{q}+\SI{0.1}{\second}$.

\subsubsection{Control and synchronization}

The laser power supply, solenoid valves, colour camera, and mass flow controllers were connected to a central control box. A LabVIEW program was used to synchronize laser heating, image acquisition, gas-flow selection, and quench triggering. This automated sequence ensured that ignition and quenching were repeatable across experiments.

\subsection{Mass measurement of initial and quenched iron particles}

The mass of iron particles was measured using a precision balance (GRAM) with an accuracy of \SI{0.1}{\milli\gram}. To improve measurement reliability, each sample was weighed at least three times under identical conditions, and the average value was used.

\rtwo{To verify that the suspension wire did not affect the mass measurement, four weights were measured in a first series of experiments:} (i) the initial iron particle, (ii) the initial iron particle together with the suspension wire, (iii) the quenched particle together with the suspension wire, and (iv) the quenched particle after removal from the suspension wire. The particle mass change during combustion was then determined \rtwo{in two ways,}
\begin{equation}
\begin{aligned}
\Delta m_{1} &= m_{\mathrm{quenched+wire}}-m_{\mathrm{initial+wire}},\\
\Delta m_{2} &= m_{\mathrm{quenched}}-m_{\mathrm{initial}}.
\end{aligned}
\label{eq:mass_gain_measurement}
\end{equation}
\rtwo{The difference $\Delta m_{1}-\Delta m_{2}$ equals the change in the mass of the suspension wire. The two values agreed within the accuracy of the balance, verifying that the mass of the wire did not change appreciably during combustion.}

\subsection{Preparation and cross-sectional analysis of quenched particles}

\label{subsec:cross_section_analysis}

The internal structure of quenched iron particles was characterized by cross-sectional scanning electron microscopy (SEM)\rtwo{,} energy-dispersive X-ray spectroscopy (EDS)\rtwo{, and electron backscatter diffraction (EBSD)}. Particles from the same quenching condition were embedded in epoxy resin and prepared using standard metallographic grinding and polishing procedures to expose the particle cross sections. Details of the sample preparation are provided in Section~S2 of the Supplementary Material.
The cross-sectional morphology was examined by SEM, the elemental distributions were characterized by EDS\rtwo{, and the phase distributions were characterized by EBSD}.
\subsection{Theoretical analysis of iron particle oxidation rates}
\label{subsec:theoretical_oxidation_rate}

A theoretical model was developed to predict the particle mass gain under the assumption of external oxygen transport control, and the prediction was compared with the experimental measurements. Because the initial heating stage is short and non-isothermal, oxygen uptake during this period was estimated rather than assuming isothermal oxidation. Details are provided in Section~S3 of the Supplementary Material. The subsequent analysis focuses on the near-isothermal combustion stage.

The model assumes that external oxygen transport is the sole rate-limiting process during oxidation. Under this assumption, the calculated oxygen uptake represents the maximum particle mass gain attainable by external oxygen transport alone. Comparison with the experimental measurements therefore provides a basis for assessing whether external oxygen diffusion remains the dominant rate-limiting mechanism throughout oxidation.
\begin{table}[!t]
\centering
\caption{Model input parameters for the W-supported particles during the near-isothermal combustion stage.}
\label{tab:density_cases}
\fontsize{8pt}{9pt}\selectfont
\setlength{\tabcolsep}{4pt}
\renewcommand{\arraystretch}{1.05}
\begin{tabular}{lll}
\toprule
\textbf{Property} & \textbf{Name} & \textbf{Value}\\
\midrule
$d_{\mathrm{p},0}$ & Initial particle diameter & $1.24 \times 10^{-3}$ m\\
$T_{\mathrm{p}}$ & Particle temperature & 1791 K\\
$X_{\mathrm{O_2},\infty}$ & Bulk oxygen mole fraction & 33\%\\
$u$ & Gas velocity & \SI[per-mode=symbol]{0.133}{\meter\per\second}\\
\bottomrule
\end{tabular}
\end{table}

Under the assumption of complete oxygen consumption at the particle surface \((X_{\mathrm{O_2},\mathrm{s}}=0)\), the maximum external oxygen transport without Stefan-flow correction is given by~\cite{mi2022quantitative}

\begin{equation}
\dot{m}_{\mathrm{O_2,max}}
=
A_{\mathrm{p}}
\frac{\mathrm{Sh}D_{\mathrm{O_2}}}{d_{\mathrm{p}}}
C_{\mathrm{O_2},\mathrm{g}},
\label{eq:o2_diffusion_no_stefan}
\end{equation}
where $A_{\mathrm{p}}$ is the particle surface area, $\mathrm{Sh}$ is the Sherwood number, $D_{\mathrm{O_2}}$ is the oxygen diffusivity, $d_{\mathrm{p}}$ is the particle diameter, and
$C_{\mathrm{O_2},\mathrm{g}}=X_{\mathrm{O_2},\infty}C_{\mathrm{g}}W_{\mathrm{O_2}}$, where $X_{\mathrm{O_2},\infty}$ is the bulk oxygen mole fraction, $C_{\mathrm{g}}$ is the total molar concentration of the gas mixture, and $W_{\mathrm{O_2}}$ is the molar mass of oxygen.

Because oxygen is consumed at the particle surface without gaseous product formation, an inward Stefan flow enhances oxygen transport relative to diffusion. This effect was accounted for by replacing $\mathrm{Sh}$ in Eq.~\ref{eq:o2_diffusion_no_stefan} with the Stefan-flow-corrected Sherwood number~\cite{spalding2013combustion},

\begin{equation}
\mathrm{Sh}_{\mathrm{Stefan}}
=
\mathrm{Sh}
\frac{\ln(1+B_m)}{B_m},
\label{eq:sh_stefan}
\end{equation}
where $B_m=-X_{\mathrm{O_2},\infty}$ for complete oxygen consumption at the particle surface. The Sherwood number was calculated from the Fr\"ossling correlation,

\begin{equation}
\mathrm{Sh}
=
2+0.6\mathrm{Re}^{1/2}\mathrm{Sc}^{1/3},
\label{eq:frossling}
\end{equation}
where
$\mathrm{Re}=\rho_{\mathrm{g}}u d_{\mathrm{p}}/\mu_{\mathrm{g}}$
and
$\mathrm{Sc}=\mu_{\mathrm{g}}/(\rho_{\mathrm{g}}D_{\mathrm{O_2}})$,
with $\rho_{\mathrm{g}}$, $u$, and $\mu_{\mathrm{g}}$ denoting the gas density, gas velocity, and gas viscosity, respectively. \rtwo{Thermal natural convection, i.e., the buoyancy-driven flow induced by the hot particle, is neglected in Eq.~\ref{eq:frossling}. For the present conditions, $\mathrm{Gr}/\mathrm{Re}^{2}\approx 1$, and an estimate shows that including it would increase the Sherwood number and the predicted mass gain by only a few percent, which does not affect the conclusions (Section~S9 of the Supplementary Material).}
\begin{figure*}[t!]
\centering

\includegraphics[width=\textwidth]{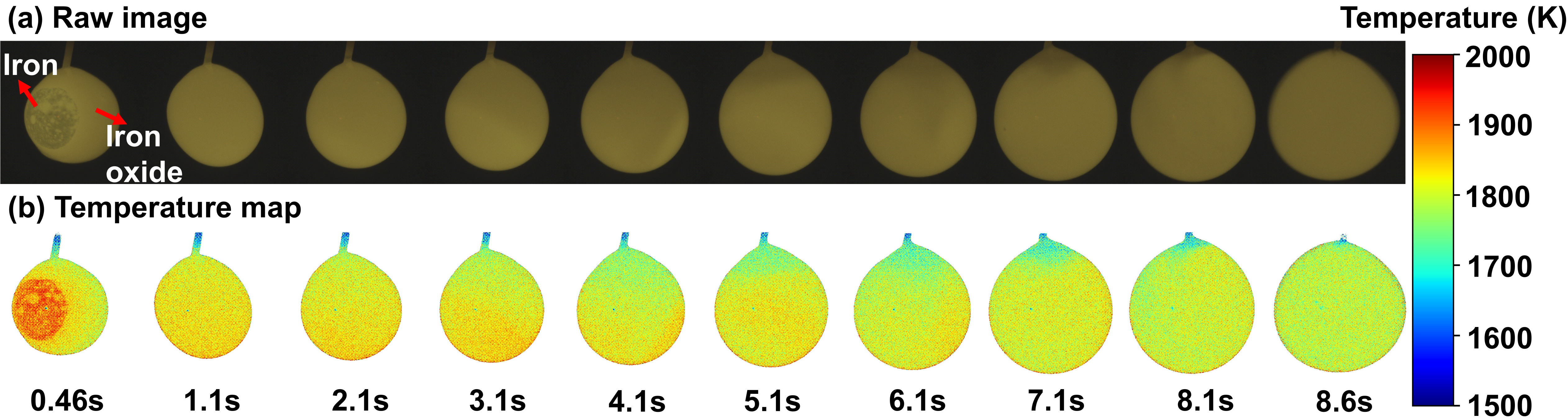}

\caption{\footnotesize Spatiotemporal evolution of the surface appearance and temperature of a representative W-supported particle during combustion. (a) Raw images. (b) Corresponding surface temperature fields reconstructed by two-colour pyrometry.}
\label{fig:RawMap}
\end{figure*}
The model calculations were performed using the experimental conditions of the representative W-supported case. The particle temperature was taken from the experimentally measured near-isothermal temperature plateau presented in Section~\ref{sec:combustion_temp}. The bulk oxygen mole fraction was fixed at \(X_{\mathrm{O_2},\infty}=0.33\), corresponding to the experimental atmosphere under which the near-isothermal combustion condition was established. The model input parameters are summarized in Table~\ref{tab:density_cases}. Gas properties, including \(\rho_{\mathrm{g}}\), \(\mu_{\mathrm{g}}\), \(D_{\mathrm{O_2}}\), and \(C_{\mathrm{g}}\), were evaluated using Cantera at the film temperature, \(T_{\mathrm{f}}=(T_{\mathrm{p}}+T_{\mathrm{g}})/2\). The Pt/Rh-supported case is presented in the Supplementary Material.

As oxidation continuously changes the particle mass and composition, the particle diameter was updated iteratively according to the evolving particle composition. Details of the particle diameter update are provided in Supplementary Material S4.

The particle mass gain was obtained by integrating the oxygen uptake rate,

\begin{equation}
\Delta m
=
\int_0^t
\dot{m}_{\mathrm{O_2,max}}
\,\mathrm{d}t,
\label{eq:mass_gain}
\end{equation}
where \(\Delta m\) is the theoretical particle mass gain used for comparison with the experimental measurements.

\section{Results}
Both W- and Pt/Rh-supported particles were investigated. Because Pt/Rh-supported particles exhibit additional support-material effects on the oxidation behaviour, which are beyond the primary scope of the present study, the following discussion focuses on the W-supported particles. The detailed Pt/Rh-supported results are provided in the Supplementary Material S5.

\subsection{Overview of iron particle combustion behaviour and temperature history}
\label{sec:combustion_temp}
Figure~\ref{fig:RawMap} summarizes the evolution of the surface morphology and temperature of a representative W-supported iron particle during combustion. At \SI{0.46}{\second}, both exposed iron (dark regions) and iron oxide (bright regions) are visible on the particle surface. As demonstrated in Ref.~\cite{tian2026spatiotemporal}, the apparent temperature difference in the corresponding two-colour pyrometry map arises from the different spectral emissivities of iron and iron oxide, rather than from a true thermal gradient. \rone{The temperature map was reconstructed with the spectral emissivity of iron oxide over the entire particle surface, so the temperature shown in the exposed-iron regions is an apparent value.} The exposed iron disappears approximately \SI{0.5}{\second} after the onset of laser heating, after which the particle surface remains uniformly covered by iron oxide throughout the remainder of combustion, consistent with the formation of a core--shell structure consisting of an iron core enclosed by an oxide shell. During this stage, only small spatial temperature variations were observed across the particle surface. Moreover, the estimated Biot number of the particle is below 0.01. \rone{Although the Biot number alone does not exclude internal temperature gradients under the non-uniform laser heating, the laser is switched off after \SIrange{0.41}{0.42}{\second},} and the relatively long duration of the near-isothermal stage provides sufficient time for thermal equilibration within the particle. Together, these observations support the assumption of a spatially uniform particle temperature adopted in the subsequent analysis.

\begin{figure*}[t!]
\centering

\includegraphics[width=360pt]{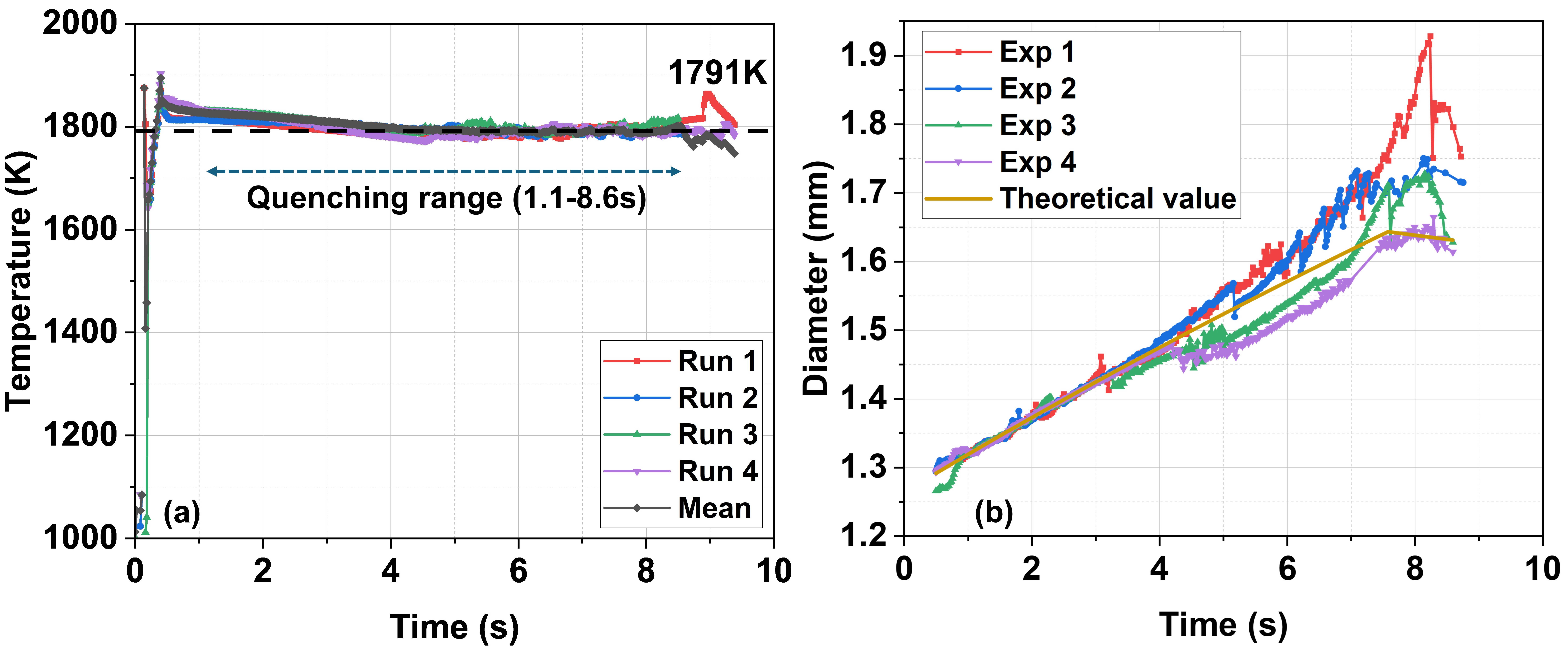}

\caption{\footnotesize Temperature and diameter evolution of W-supported particles during combustion. (a) Particle temperature histories measured in four repeated experiments. The black curve represents the mean temperature history, the black dashed line indicates the near-isothermal temperature (1791 K), and the blue dashed double-headed arrow marks the near-isothermal quenching period (1.1--8.6 s). (b) Corresponding particle diameter evolution. The yellow curve represents the model prediction.}
\label{W wire T}
\end{figure*}

Figure~\ref{W wire T}(a) shows the combustion temperature histories of W-supported particles. Following rapid laser heating, the particle temperature stabilizes at approximately 1791~K, slightly below the melting point of iron (1811~K), with closely overlapping temperature histories observed across repeated experiments. \rtwo{The near-isothermal stage results from a balance between heat release and heat loss: at the beginning of this stage, the heat released by oxidation is approximately equal to the sum of the losses by radiation, convection, and conduction through the suspension wire (Section~S9 of the Supplementary Material). According to the Fe--O phase diagram~\cite{hidayat2015thermodynamic}, iron oxide in contact with iron melts at approximately \SI{1644}{\kelvin}, whereas the melting point of iron is \SI{1811}{\kelvin}. At the present temperature, the oxide shell is therefore liquid, and the iron core is most likely solid. The present experiments thus examine oxidation through a liquid oxide shell close to the melting point of iron. Since oxygen also has to cross a liquid oxide layer during the liquid-phase oxidation of micrometre-sized particles, the results are relevant to that stage, as discussed in Section~\ref{sec:applicability}.} Based on this near-isothermal behaviour, quenching experiments were performed between 1.1 and \SI{8.6}{\second}, as indicated by the blue dashed double-headed arrow. Figure~\ref{W wire T}(b) shows the corresponding particle diameter evolution during this period. The predicted particle diameter generally agrees with the experimental measurements during most of the oxidation process. After reaching the peak, the predicted diameter decreases as the metallic iron is depleted and further oxidation is assumed to proceed from FeO toward the denser Fe$_3$O$_4$ phase. In contrast, the measured diameters remain systematically larger than the model prediction at the late oxidation stage. This discrepancy may be associated with the evolution of the core--shell structure and possible gas formation within the particle during oxidation, although the underlying mechanism remains unclear.
\begin{figure}[h!]
\centering
\includegraphics[width=180pt]{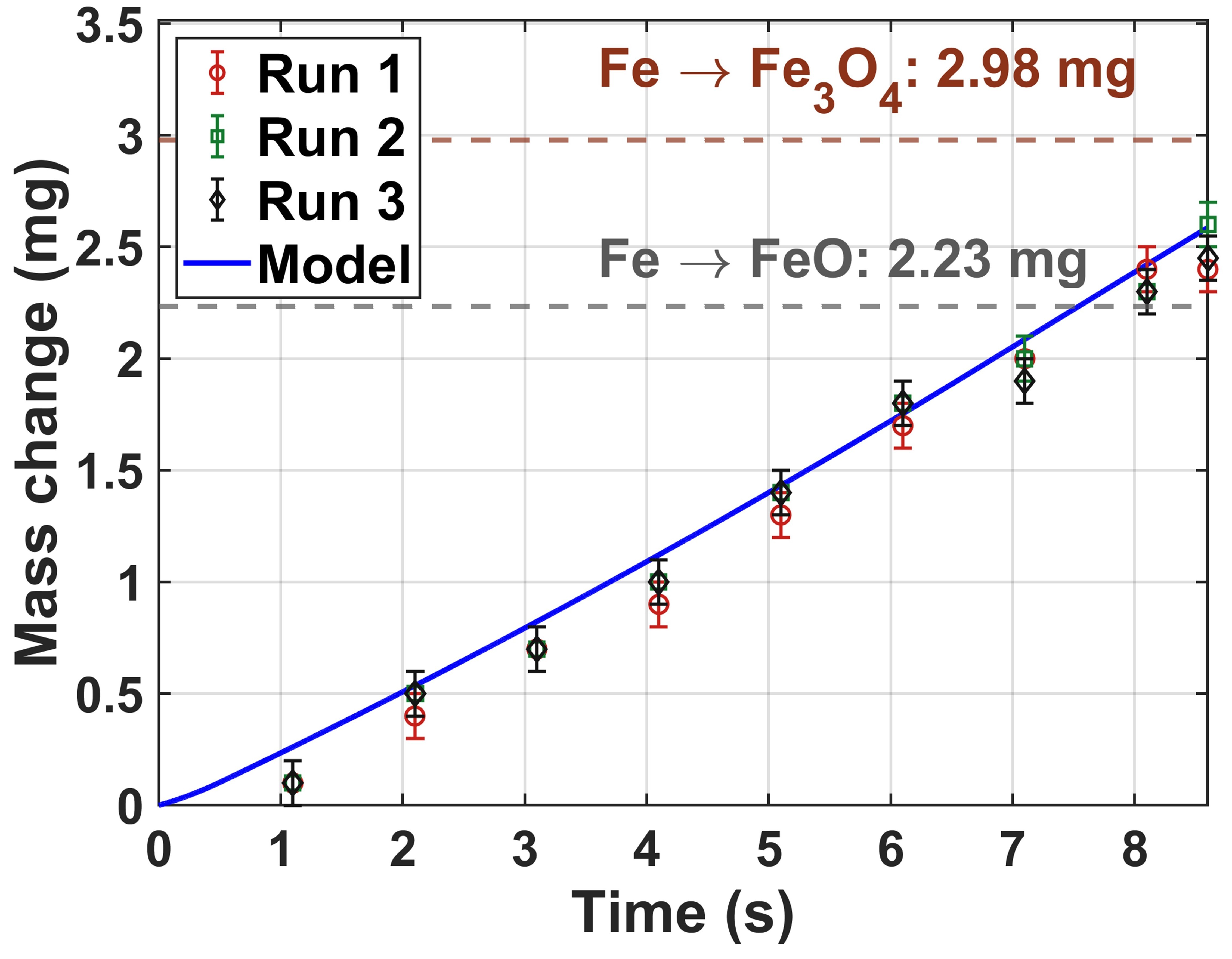}
\caption{\footnotesize Mass gain of W-supported particles during combustion. Each symbol represents an individual particle. Three independent particles were analysed at each quenching time (\SI{1}{\second} intervals, with a final interval of \SI{0.5}{\second}). The blue line shows the model prediction. Error bars indicate the measurement accuracy of the balance. The dashed lines indicate the theoretical mass gains corresponding to complete oxidation to FeO and Fe$_3$O$_4$. }
\label{Mass gain W}
\end{figure}
\subsection{Oxidation rate of burning iron particles at different combustion stages}

The oxidation progress was quantified from the particle mass gain measured at different quenching times. Figure~\ref{Mass gain W} shows the measured mass gain of W-supported particles ($n=27$). At each quenching condition, three independent particles were analysed, and each particle was weighed at least three times. The reported mass of each particle corresponds to the average of the repeated measurements, while the error bars represent the measurement accuracy of the analytical balance (\SI{0.1}{\milli\gram}). The small scatter among particles quenched under identical conditions indicates good measurement repeatability.

Figure~\ref{Mass gain W} presents the mass evolution of W-supported particles. The nominal quenching interval was \SI{1}{\second}, with quenching triggered at every integer second and at \SI{8.5}{\second}. Accounting for the experimentally determined quenching delay of approximately \SI{0.1}{\second}, the corresponding effective quenching times ranged from 1.1 to \SI{8.6}{\second}. The particle mass increases continuously with combustion time. Within the experimental uncertainty, the measured mass gain agrees well with the external mass-transport-limited oxidation-rate model incorporating the effects of Stefan flow throughout the investigated quenching interval.

At the final two quenching times (\SI{8.1}{\second} and \SI{8.6}{\second}), the measured mass gain exceeds the stoichiometric mass gain corresponding to complete conversion of Fe to FeO, while remaining below that corresponding to complete conversion to Fe$_3$O$_4$. \rtwo{Together with the cross-sectional observations, this} suggests that the metallic iron core has been almost completely consumed by the end of the isothermal combustion stage, \rtwo{although} complete conversion to Fe$_3$O$_4$ has not yet occurred.

\subsection{Cross-sectional analysis of quenched iron particles}

\begin{figure*}[ht!]
\centering

\includegraphics[width=0.75\textwidth]{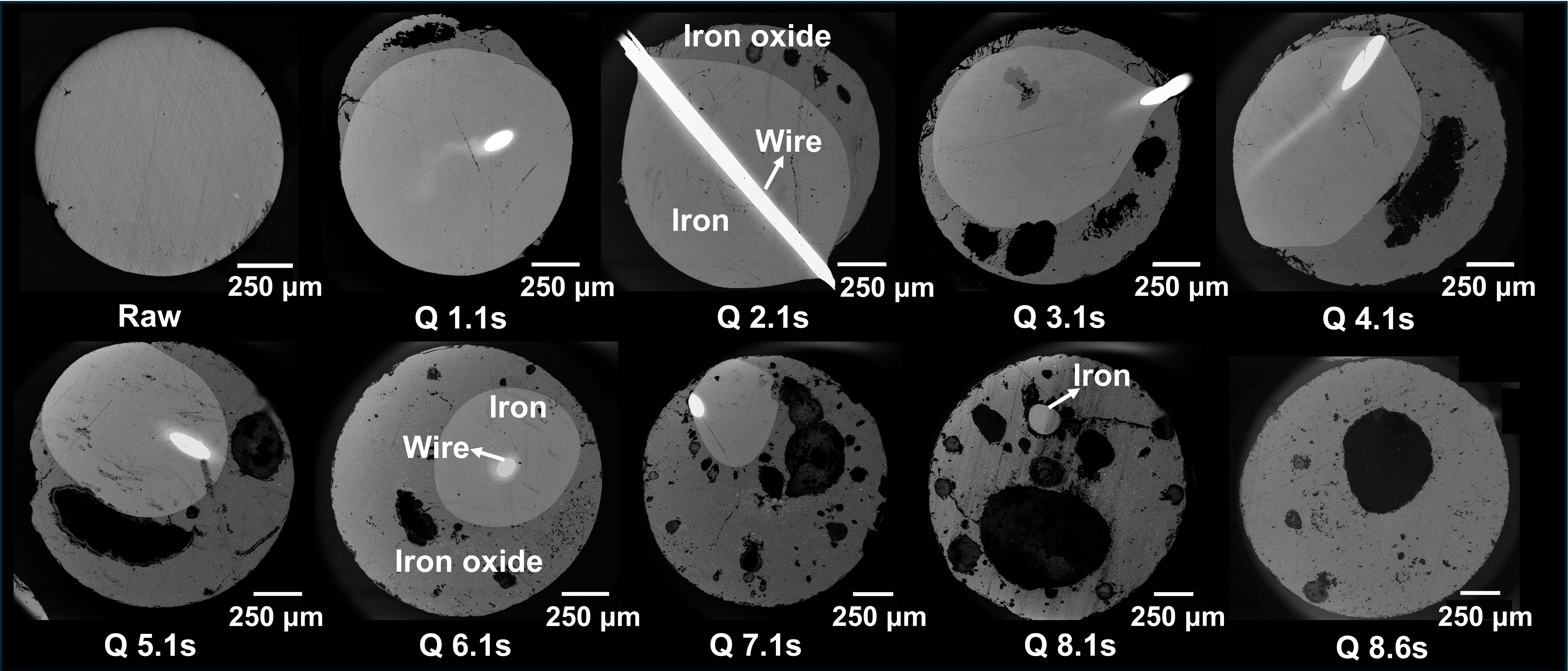}

\caption{\footnotesize Representative cross sections of quenched W-supported particles. Particles were quenched at the indicated times during combustion to reveal the evolution of the internal microstructure.}
\label{fig:WInternal }
\end{figure*}
\begin{figure*}[t!]
\centering
\includegraphics[width=0.8\textwidth]{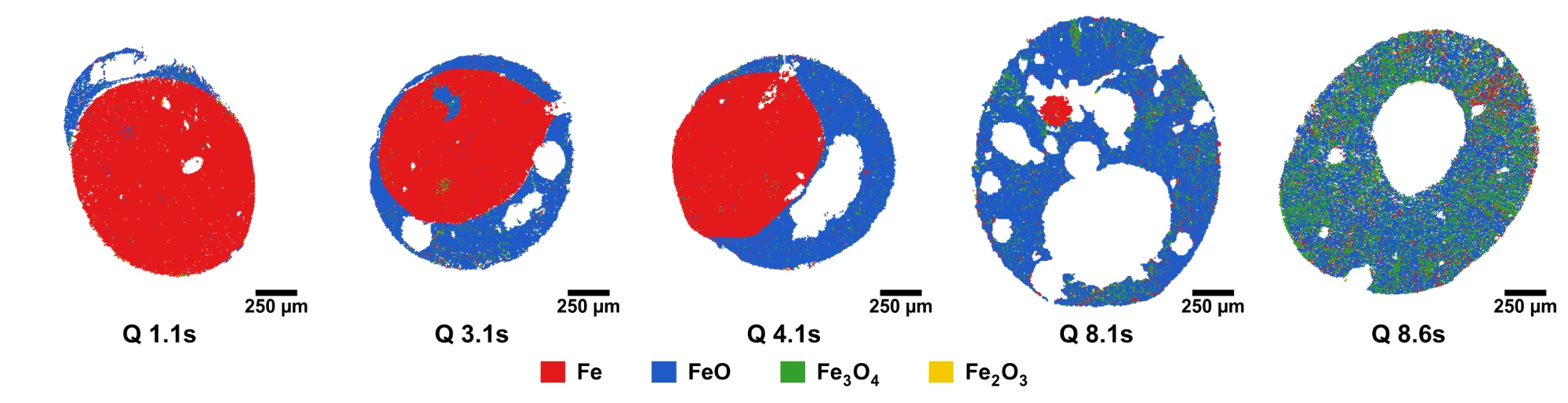}
\caption{\footnotesize \rtwo{EBSD phase maps of cross sections of W-supported particles quenched at the indicated times. Red: Fe; blue: FeO; green: Fe$_3$O$_4$; yellow: Fe$_2$O$_3$. }}
\label{fig:phase_maps}
\end{figure*}
\begin{figure*}[t!]
\centering

\includegraphics[width=0.75\textwidth]{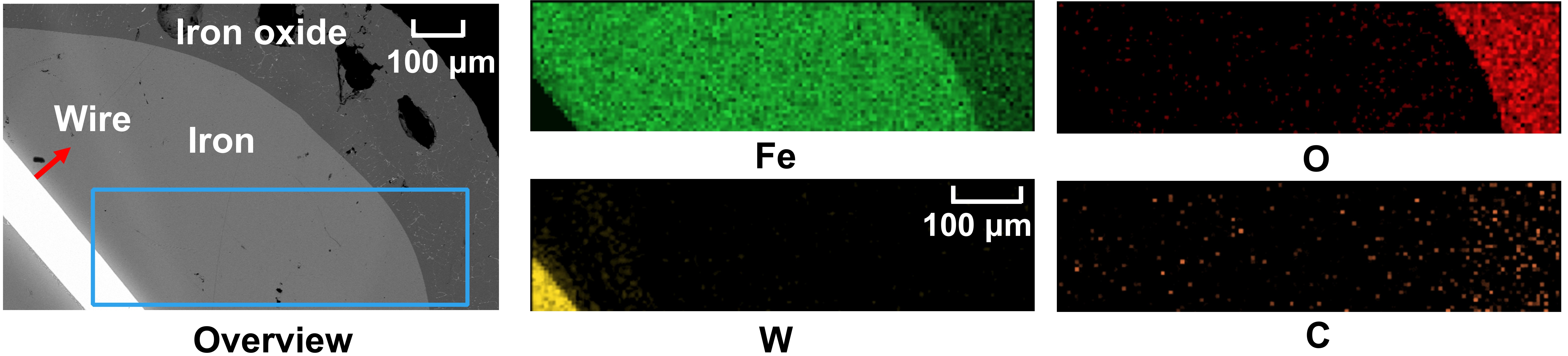}

\caption{\footnotesize  Magnified SEM image of the suspension wire/iron particle interface in a representative W-supported iron particle quenched at \SI{2.1}{\second}. The blue rectangle marks the region of interest (ROI) selected for EDS analysis. The EDS elemental maps show that tungsten is concentrated in the suspension wire, while only negligible tungsten is detected in the adjacent metallic iron and iron oxide. This indicates limited dissolution of tungsten into the particle and no formation of a continuous tungsten-rich impurity layer.}
\label{EDSW}
\end{figure*}
 To reveal the internal evolution during oxidation, the quenched particles were examined by cross-sectional SEM\rtwo{, EDS, and EBSD}. \rtwo{Because a polished section does not necessarily pass through the centre of the particle, the apparent core size depends on the position of the cut and is therefore not used quantitatively. Nevertheless, the presence of a metallic core can be reliably identified in the observed sections from its distinct metallic appearance relative to the surrounding oxide. The sections were inspected during progressive grinding and polishing to examine the particle interior at different depths. The cross sections are therefore used as qualitative evidence of the core--shell structure and whether a metallic core remains, while the quantitative analysis relies on the mass gain.}

The evolution of the internal microstructure of W-supported iron particles is shown in Fig.~\ref{fig:WInternal }. The different grey levels correspond to different phases: the light-grey region is the metallic iron core, the dark-grey region is the iron oxide shell, and the bright white region corresponds to the W suspension wire. As combustion proceeds, the metallic iron core gradually shrinks while the oxide shell continuously thickens. At the final quenching time (\SI{8.6}{\second}), no metallic iron can be identified in the particle cross section, indicating that the iron core has been completely consumed between \SI{8.1}{\second} and \SI{8.6}{\second}. This is consistent with the measured mass gain, which exceeds the stoichiometric value corresponding to complete conversion of Fe to FeO during the same period. \rtwo{The EBSD phase maps in Fig.~\ref{fig:phase_maps} show that, from 1.1 to \SI{8.1}{\second}, the shell around the metallic core consists mainly of FeO, with only small, locally distributed amounts of Fe$_3$O$_4$, and that only a small Fe residue remains at \SI{8.1}{\second}. At \SI{8.6}{\second}, FeO and Fe$_3$O$_4$ are intermixed throughout the particle, consistent with the measured mass gain, which lies between the values for complete conversion to FeO and to Fe$_3$O$_4$. Fe$_2$O$_3$ is not observed at any quench time.}

To examine the influence of the wire support, EDS elemental mapping was performed on a representative W-supported particle (Fig.~\ref{EDSW}). The elemental maps include Fe, O, W, and C. The carbon signal originates mainly from the sample preparation process and is therefore not discussed further. Tungsten remains largely confined to the suspension wire, with only negligible diffusion into the iron particle. Consistently, the W/Fe atomic ratio in the oxide shell remained below approximately 0.01 throughout combustion (Supplementary Material S6), indicating that the influence of the tungsten support on the oxidation process was negligible. The contribution of tungsten oxidation was therefore neglected in the model. The W-supported particles consequently provide the quantitative basis for examining the \rtwo{rate-limiting mechanism of iron oxidation through a liquid oxide shell}.

\section{Discussion}
\rtwo{The Introduction listed three possible sources of the discrepancies reported under oxygen-rich conditions. Transport through the oxide shell can be assessed using the present measurements and is therefore considered first. Surface chemisorption, evaporation, and temperature measurement errors are not investigated in these experiments; their potential contributions are discussed in Section~\ref{sec:discrepancies}.}

\subsection{Internal transport: constraints from the present experiments}
\label{sec:applicability}

The oxidation of W-supported millimetre-sized particles remains in good agreement with the external mass-transport-limited oxidation-rate model throughout the near-isothermal combustion stage until the iron core is \rtwo{nearly} consumed. \rtwo{This section uses this result to constrain transport through the oxide shell and assesses whether this transport could become rate-limiting for micrometre-sized particles or at higher temperatures. To this end,} a theoretical transition condition is established \rtwo{between} external oxygen transport and internal transport through the oxide shell.

\begin{figure*}[t!]
\centering

\includegraphics[width=0.7\textwidth]{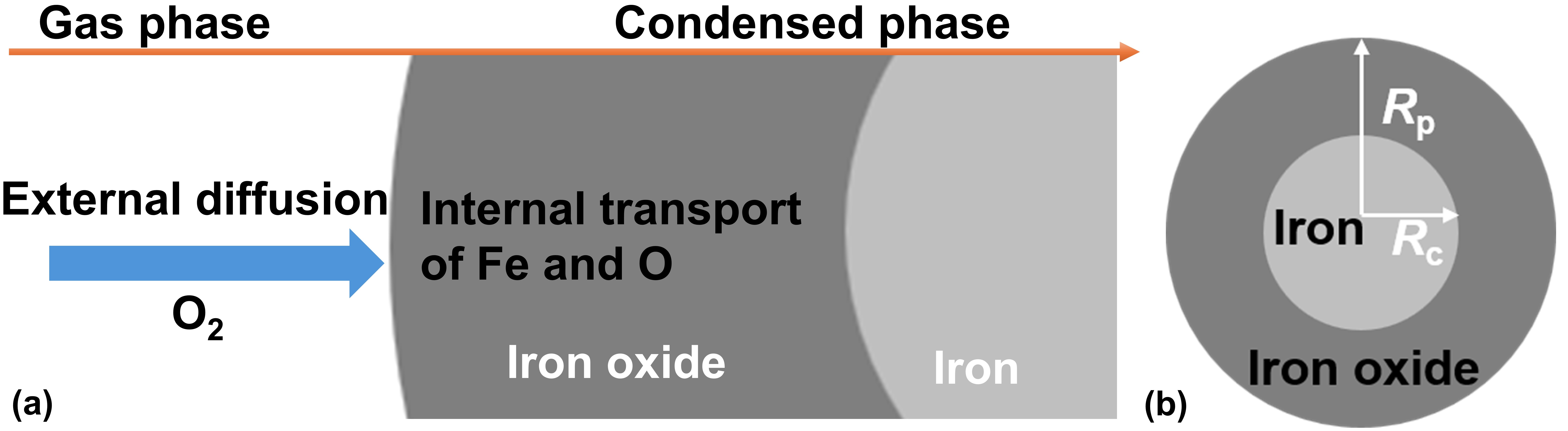}

\caption{\footnotesize Schematic illustration of the two \rtwo{possible} rate-limiting steps during iron particle oxidation. Oxygen is first transported from the surrounding gas to the particle surface by external diffusion, followed by \rtwo{internal transport of Fe and O through the oxide shell}. The corresponding core--shell geometry is characterized by the particle radius $R_p$ and the metallic core radius $R_c$.}
\label{SchematicP}
\end{figure*}

As illustrated schematically in Fig.~\ref{SchematicP}, the oxidation process is described using a core--shell model, which has been widely adopted in previous studies of high-temperature iron particle combustion~\cite{fujinawa2023combustion,thijs2025internal}. In this framework, the particle consists of a metallic iron core with radius $R_c$ surrounded by an oxide shell with outer radius $R_p$. Oxygen is transported from the surrounding gas to the particle surface\rtwo{, and the reaction then requires internal transport of Fe and O through the oxide shell~\cite{fujinawa2023combustion,thijs2025internal}. This internal transport is described here by an effective transport coefficient, $k_{\mathrm{ox}}$.} Surface chemisorption is assumed to be sufficiently fast in the present analysis, while the potential influence of this assumption is discussed in the following section. Under quasi-steady conditions, oxygen conservation requires the external and internal oxygen transport fluxes to be equal at the particle surface. The transition between external transport and internal transport is therefore evaluated by comparing the maximum external oxygen transport flux with the internal \rtwo{transport capacity, expressed as an equivalent oxygen flux}.

Based on the external mass-transport-limited oxidation-rate model presented in Section~\ref{subsec:theoretical_oxidation_rate}, the maximum external oxygen transport flux under the assumption of complete oxygen consumption at the particle surface is given by

\begin{equation}
j_{\mathrm{O_2},\mathrm{ext}}^{\max}
=
\frac{\mathrm{Sh}_{\mathrm{Stefan}}D_{\mathrm{O_2}}}{2R_{\mathrm{p}}}
C_{\mathrm{O_2},\mathrm{g}}.
\label{eq:o2_external_flux}
\end{equation}

For the internal process, the oxide shell is represented by an effective iron oxide layer to account for the coexistence of multiple oxide phases. Following Fujinawa et al.~\cite{fujinawa2023combustion}, the corresponding oxygen flux through the oxide shell is

\begin{equation}
j_{\mathrm{O},\mathrm{int}}
=
\omega_{\mathrm{O},\mathrm{ox}}
\rho_{\mathrm{ox}}
\frac{R_{\mathrm{c}}}
{R_{\mathrm{p}}(R_{\mathrm{p}}-R_{\mathrm{c}})}
k_{\mathrm{ox}}(T_{\mathrm{p}}),
\label{eq:o2_internal_flux_radius}
\end{equation}
where $\rho_{\mathrm{ox}}$ is the effective oxide density, $\omega_{\mathrm{O},\mathrm{ox}}$ is the oxygen mass fraction in the effective oxide shell, and $k_{\mathrm{ox}}(T_{\mathrm{p}})$ is the effective temperature-dependent transport parameter describing \rtwo{the transport of Fe and O} through the oxide shell.

Introducing the dimensionless core radius, $\chi=R_{\mathrm{c}}/R_{\mathrm{p}}$, Eq.~\ref{eq:o2_internal_flux_radius} becomes

\begin{equation}
j_{\mathrm{O},\mathrm{int}}
=
\frac{\omega_{\mathrm{O},\mathrm{ox}}\rho_{\mathrm{ox}}}{R_{\mathrm{p}}}
\frac{\chi}{1-\chi}
k_{\mathrm{ox}}(T_{\mathrm{p}}).
\label{eq:o2_internal_flux_dimensionless}
\end{equation}

Based on oxygen mass conservation, the transition criterion is defined by the equality of the maximum external oxygen transport flux and the internal oxygen transport flux,
\(j_{\mathrm{O_2},\mathrm{ext}}^{\max}=j_{\mathrm{O},\mathrm{int}}\).
Substituting Eqs.~\ref{eq:o2_external_flux} and
\ref{eq:o2_internal_flux_dimensionless} gives

\begin{equation}
\frac{\mathrm{Sh}_{\mathrm{Stefan}}D_{\mathrm{O_2}}}{2}
C_{\mathrm{O_2},\mathrm{g}}
=
\omega_{\mathrm{O},\mathrm{ox}}
\rho_{\mathrm{ox}}
\frac{\chi}{1-\chi}
k_{\mathrm{ox}}(T_{\mathrm{p}}).
\label{eq:size_independent_transition}
\end{equation}

The corresponding critical dimensionless core radius, $\chi_{\mathrm{cr}}$, marking the transition from external \rtwo{oxygen transport} to internal \rtwo{transport} control, is given by

\begin{equation}
\chi_{\mathrm{cr}}
=
\frac{
\mathrm{Sh}_{\mathrm{Stefan}}
D_{\mathrm{O_2}}
C_{\mathrm{O_2},\mathrm{g}}
}{
2\omega_{\mathrm{O},\mathrm{ox}}
\rho_{\mathrm{ox}}
k_{\mathrm{ox}}(T_{\mathrm{p}})
+
\mathrm{Sh}_{\mathrm{Stefan}}
D_{\mathrm{O_2}}
C_{\mathrm{O_2},\mathrm{g}}
}.
\label{eq:critical_chi}
\end{equation}

\rtwo{Equation~\ref{eq:critical_chi} can be written as}
\begin{equation}
\chi_{\mathrm{cr}}
=
\frac{1}{1+k_{\mathrm{ox}}/k^{*}},
\qquad
k^{*}
=
\frac{
\mathrm{Sh}_{\mathrm{Stefan}}
D_{\mathrm{O_2}}
C_{\mathrm{O_2},\mathrm{g}}
}{
2\omega_{\mathrm{O},\mathrm{ox}}
\rho_{\mathrm{ox}}
},
\label{eq:kstar}
\end{equation}
\rtwo{where $k^{*}$ depends only on the external transport and has the same dimension as $k_{\mathrm{ox}}$, so that the transition is determined by the ratio $k_{\mathrm{ox}}/k^{*}$.} \rtwo{The agreement with the external-transport limit until the iron core is nearly consumed implies that $\chi_{\mathrm{cr}}$ is small under the present conditions.}

\rtwo{Neither $k_{\mathrm{ox}}$ nor $k^{*}$ contains the particle radius explicitly; the particle size enters only through $\mathrm{Sh}_{\mathrm{Stefan}}$ in $k^{*}$. When only the particle diameter is reduced, from \SI{1.24}{\milli\meter} to \SI{50}{\micro\meter}, $\mathrm{Sh}_{\mathrm{Stefan}}$ decreases from about 3.2 to about 2.6 because the convective contribution decreases with the Reynolds number, which lowers $k^{*}$ and hence $\chi_{\mathrm{cr}}$. Because the experimental results indicate that $\chi_{\mathrm{cr}}$ is already small for the present particles, a transition to internal transport control is not expected for micrometre-sized particles at the same temperature and at oxygen concentrations up to at least 33~vol.\%~O$_2$, which includes the oxygen-rich conditions above approximately 26~vol.\% for which the discrepancies were reported.}

\rtwo{The value of $\chi_{\mathrm{cr}}$ cannot be determined from the present data,} because the effective oxide transport parameter, $k_{\mathrm{ox}}(T_p)$, has not yet been experimentally determined for molten iron oxide. Nevertheless, Eq.~\ref{eq:kstar} shows that an increase in $k_{\mathrm{ox}}(T_p)$ \rtwo{relative to $k^{*}$} shifts the transition toward smaller values of $\chi_{\mathrm{cr}}$, allowing external oxygen transport to remain rate-limiting until closer to complete consumption of the iron core. \rtwo{Internal transport in the oxide is likely to increase with temperature more strongly than $k^{*}$, which depends on temperature only through the gas-phase properties. At the higher temperatures of practical iron-particle combustion, $\chi_{\mathrm{cr}}$ is therefore expected to be even smaller than in the present experiments. At these temperatures, the iron core is also molten, whereas it is most likely solid in the present experiments. This does not introduce an additional transport resistance in the core--shell description, because oxygen still has to cross the liquid oxide shell to reach the metal.}

\subsection{Mechanisms not investigated in the present experiments}
\label{sec:discrepancies}

\rtwo{The present results show that internal transport does not limit the oxidation rate of millimetre-sized particles at 33~vol.\% \ce{O2} and \SI{1791}{\kelvin}. If the hypothesis of the previous section holds, the model--experiment discrepancies reported for micrometre-sized particles under oxygen-rich conditions are unlikely to originate from internal transport alone, and other mechanisms that are not directly investigated in the experimental study need to be considered: surface chemisorption, evaporation, and errors in the measured particle temperature. These are discussed in turn below.}

\subsubsection*{\rone{Surface chemisorption}}
\rone{Thijs et al.~\cite{thijs2023surface} showed that the mass accommodation coefficient of oxygen, $\alpha_{\mathrm{m}}$, depends strongly on the oxygen atomic fraction at the particle surface, but only weakly on the surface temperature. In their two-layer description, gas-phase diffusion and surface absorption act in series. Equating the two fluxes, with the Sherwood number and $\alpha_{\mathrm{m}}$ treated as constants, gives, for particles much larger than the mean free path of the gas, the oxygen flux to the particle, $j_{\mathrm{O_2}}$, relative to the maximum external oxygen transport flux of Eq.~\ref{eq:o2_external_flux} (Section~S10 of the Supplementary Material):}
\begin{equation}
\frac{j_{\mathrm{O_2}}}{j_{\mathrm{O_2},\mathrm{ext}}^{\max}}
=
\frac{1}{1+R_{1}/(\alpha_{\mathrm{m}}R_{\mathrm{p}})},
\;\;
R_{1}=\frac{2\mathrm{Sh}_{\mathrm{Stefan}}D_{\mathrm{O_2}}\rho_{\mathrm{f}}}{\bar{v}\rho_{\mathrm{s}}},
\label{eq:chemisorption}
\end{equation}
\rone{where $\bar{v}$ is the mean molecular speed of oxygen, and $\rho_{\mathrm{f}}$ and $\rho_{\mathrm{s}}$ are the gas densities at the film and surface temperatures. $R_{1}$ is a length of the order of \SI{1}{\micro\meter}, and $R_{1}/(\alpha_{\mathrm{m}}R_{\mathrm{p}})$ is the ratio of the chemisorption resistance to the diffusion resistance. Equation~\ref{eq:chemisorption} shows that the influence of chemisorption depends on the particle size: for a given $\alpha_{\mathrm{m}}$, it is negligible when $R_{\mathrm{p}}\gg R_{1}/\alpha_{\mathrm{m}}$ and increases as the particle size decreases. For the present millimetre-sized particles, $R_{\mathrm{p}}$ exceeds $R_{1}$ by more than two orders of magnitude, so the oxidation rate is insensitive to $\alpha_{\mathrm{m}}$. The agreement observed here therefore does not exclude a chemisorption limitation for micrometre-sized particles, for which this effect is much stronger.}

\subsubsection*{\rone{Evaporation}}
\rone{The present analysis does not account for evaporation and the associated gas-phase reactions. Under the conditions considered here, evaporation is negligible: the vapour pressure of iron at \SI{1791}{\kelvin} is approximately \SI{3}{\pascal}~\cite{alcock1984vapour}, four orders of magnitude below the oxygen partial pressure. At higher temperatures and oxygen concentrations, however, evaporation may become significant. Ueda et al.~\cite{ueda2026effect} observed that the time to peak temperature deviates from the diffusion-limited trend at oxygen mole fractions of 0.4 and above, and that, at 0.5 and above, the peak particle temperature levels off near the boiling point of iron and nanoparticle halos appear around the particle. They attributed this behaviour to a shift from diffusion-controlled to evaporation-influenced combustion. These oxygen concentrations are well above the approximately 26~vol.\% at which the discrepancies start to appear. In addition, the boundary-layer-resolved simulations of Thijs et al.~\cite{thijs2025internal}, which include evaporation, still overestimate the particle temperature above this oxygen concentration. Evaporation is therefore unlikely to be the main cause of the discrepancies near their onset, although it may become important at much higher oxygen concentrations.}

\subsubsection*{\rtwo{Temperature measurements}}
\rtwo{Part of the reported discrepancies may arise from the temperature measurement itself.} Recent work by Li et al.~\cite{li2026critical} showed that nanoparticle clouds formed around burning iron particles can interfere with optical temperature measurements, particularly at high oxygen concentrations. This effect may introduce additional uncertainty in the measured particle temperature and consequently in model--experiment comparisons. \rtwo{It was not examined in the present work, in which evaporation, and hence nanoparticle formation, is expected to be weak.} Future work should quantify the influence of nanoparticle formation on particle-temperature measurements under high \ce{O2} concentrations, providing a more reliable experimental basis for validating oxidation-rate models.

\section{Conclusions}

A methodology based on millimetre-sized iron particles and controlled quenching was developed to enable time-resolved mass-gain measurements under near-isothermal oxidation conditions. Combined with cross-sectional microstructural characterization and theoretical analysis, the measured mass-gain evolution was quantitatively compared with model predictions and directly related to the evolution of the internal particle structure. The main conclusions are as follows:

\begin{enumerate}

\item
The oxidation of tungsten (W)-supported iron particles remained in good agreement with the external mass-transport-limited oxidation-rate model throughout the near-isothermal combustion stage until the iron core was \rtwo{nearly} consumed, providing direct experimental evidence that external oxygen transport remained the governing rate-limiting mechanism.

\item
\rtwo{A transition condition between external oxygen transport and internal transport through the oxide shell was derived. The particle size enters this condition only through the Sherwood number, so that a transition to internal transport control is not expected for micrometre-sized particles at the same temperature and at oxygen concentrations up to at least 33~vol.\%. Internal transport is likely faster at higher temperatures, which makes such a transition even less likely there.}

\end{enumerate}

These findings provide a quantitative basis for understanding the rate-limiting mechanism observed near the iron melting point and \rtwo{constrain the role of internal transport in the combustion of smaller particles and at higher temperatures}. \rone{Surface chemisorption, whose influence increases as the particle size decreases, evaporation, and uncertainties in the measured particle temperature are not investigated in the present experiments and remain possible contributors to the discrepancies reported for micrometre-sized particles under oxygen-rich conditions.}

\section*{CRediT authorship contribution statement}

\textbf{Wenjiang Tian:} Conceptualization, Methodology, Investigation, Formal analysis, Data curation, Visualization, Writing -- original draft. \textbf{Pau Pascual Rovira:}  Investigation, Formal analysis, Data curation. \textbf{Yuriy Shoshin:} Methodology, Writing -- review \& editing. \textbf{Viktor Kornilov:} Methodology, Writing -- review \& editing. \textbf{XiaoCheng Mi:} Conceptualization, Methodology, Formal analysis, Supervision, Writing -- review \& editing.

\section*{Declaration of competing interest}

The authors declare no competing interests.

\section*{Acknowledgements}

 W.T. was supported by the China Scholarship Council (Grant No. 202306420013). W.T. thanks Liulin Cen for sharing the calculation code used for the theoretical prediction of external transport in this study.
 
\section*{Supplementary material}

Supplementary material includes additional experimental and model details, the Pt/Rh-supported particle results and analysis, and supporting figures.
\section*{Declaration of generative AI and AI-assisted technologies in the manuscript preparation process}

During the preparation of this work the authors used ChatGPT (OpenAI) and Claude (Anthropic) in order to improve the language and readability of the manuscript, to assist in preparing the figures, and to double-check the mathematical derivations in the theoretical analysis. After using these tools/services, the authors reviewed and edited the content as needed and take full responsibility for the content of the published article.
\FloatBarrier

\bibliographystyle{cnf-num}
\bibliography{cnf-refs}

\end{document}

\title{
{\fontsize{24}{28}\selectfont\bfseries Supplementary Material}\\[0.8cm]
{\fontsize{18}{22}\selectfont\bfseries
Experimental investigation of rate-limiting mechanisms in high-temperature combustion of millimetre-sized iron particles}
}

\author{Wenjiang Tian$^{1}$, Pau Pascual Rovira$^{1}$, Yuriy Shoshin$^{1}$,\\
Viktor Kornilov$^{1}$, and XiaoCheng Mi$^{1,2,*}$\\[0.8em]
\small $^{1}$Power and Flow Section, Department of Mechanical Engineering,\\
\small Eindhoven University of Technology, Eindhoven, The Netherlands\\
\small $^{2}$Eindhoven Institute of Renewable Energy Systems (EIRES),\\
\small Eindhoven University of Technology, Eindhoven, The Netherlands\\[0.5em]
\small $^{*}$Corresponding author: x.c.mi@tue.nl}

\date{}
\maketitle
\thispagestyle{plain}

\section{Image-based particle diameter measurement}
\label{sec:diameter_measurement}

Particle diameters were extracted from the same image sequences used for temperature measurement. Before image analysis, an absolute spatial calibration was performed for the imaging configuration, giving an object-plane pixel size of approximately \(2.5~\mu\mathrm{m}\,\mathrm{px}^{-1}\). This calibration was used to convert all measured image lengths from pixels to physical units.

\begin{figure}[h!]
\centering
\includegraphics[width=192pt]{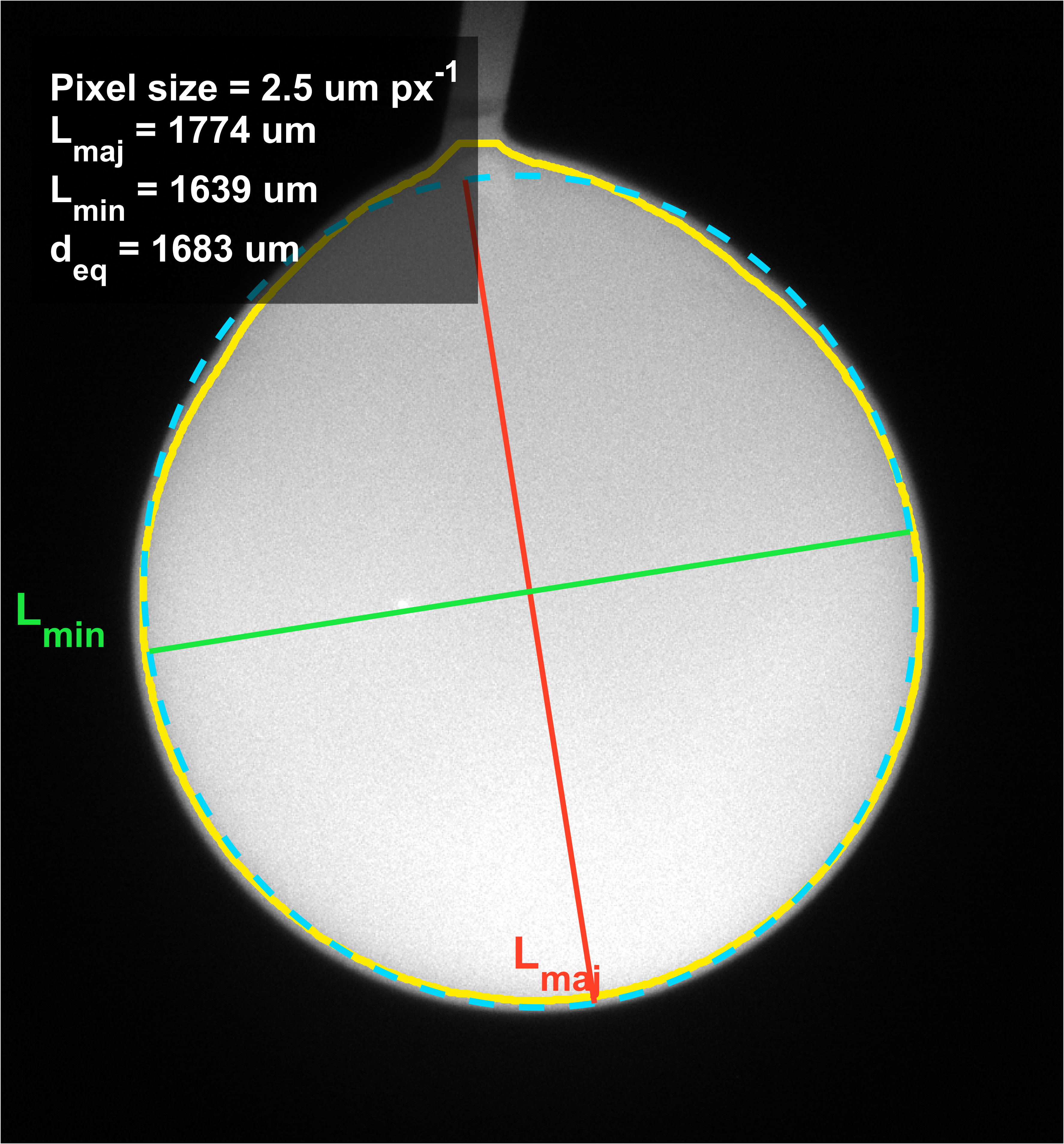}
\caption{\footnotesize  Example of the image-based particle diameter measurement. 
    The yellow curve indicates the segmented particle contour, and the cyan dashed curve shows the equivalent ellipse used for diameter evaluation. 
    The red and green lines denote the measured major and minor axes, \(L_{\mathrm{maj}}\) and \(L_{\mathrm{min}}\), respectively.}
\label{fig:diameter_extraction_example}
\end{figure}

Each raw BayerRG image was first demosaiced and converted to a greyscale intensity image. A background correction was then applied to reduce the effect of non-uniform illumination. The particle region was identified by intensity-based segmentation, followed by morphological hole filling and removal of small isolated objects. When several connected regions were detected, the component closest to the image centre was selected as the burning particle. An example of the segmented particle contour and the corresponding equivalent ellipse is shown in Fig.~\ref{fig:diameter_extraction_example}.

The projected particle contour was represented by an equivalent ellipse, from which the major and minor axis lengths, \(L_{\mathrm{maj}}\) and \(L_{\mathrm{min}}\), were obtained. The particle was then approximated as an axisymmetric ellipsoid with semi-axes
\begin{equation}
a = \frac{L_{\mathrm{maj}}}{2}, \qquad
b = c = \frac{L_{\mathrm{min}}}{2}.
\end{equation}
The particle volume was calculated as
\begin{equation}
V_{\mathrm{p}} = \frac{4}{3}\pi a b c.
\end{equation}
The reported particle diameter is the volume-equivalent spherical diameter,
\begin{equation}
d_{\mathrm{eq}} =
2\left(\frac{3V_{\mathrm{p}}}{4\pi}\right)^{1/3}.
\end{equation}
This definition accounts for moderate particle deformation and avoids relying on a single projected length scale. The volume-equivalent spherical diameter, \(d_{\mathrm{eq}}\), is denoted by \(d_{\mathrm{p}}\) in the main text for consistency with the oxidation model.

\section{\texorpdfstring{Preparation of particle cross sections for SEM\rtwo{,} EDS\rtwo{, and EBSD} analysis}{Preparation of particle cross sections for SEM, EDS, and EBSD analysis}}

Particles quenched under the same combustion conditions were mounted together in epoxy resin for cross-sectional analysis. Before mounting, each particle was placed at the bottom of a cylindrical mould. An epoxy mixture consisting of resin, hardener, and conductive carbon powder (\SI{10}{\nano\meter}) at a weight ratio of 25:3:4 was then poured into the mould while minimizing air-bubble formation. After curing, the epoxy mount was removed from the mould.

The embedded particles were prepared using standard metallographic procedures. Grinding was performed sequentially using 320, 800, 2000, and 4000 grit SiC papers until approximately half of each particle was exposed. The specimens were subsequently polished using \SI{3}{\micro\meter} and \SI{1}{\micro\meter} diamond suspensions. After polishing, the samples were ultrasonically cleaned in ethanol to remove residual polishing debris. \rtwo{For EBSD analysis, the cross sections were additionally polished by argon ion polishing after mechanical polishing.}

To improve the reliability of the measurements, both the top and bottom surfaces of the epoxy mount were polished flat before SEM\rtwo{,} EDS\rtwo{, and EBSD} characterization.

\section{Estimation of oxygen uptake during the initial heating stage}

The oxidation model presented in the main text applies to the subsequent near-isothermal combustion stage. However, a limited amount of oxidation also occurs during the initial laser-heating period before the particle reaches the near-isothermal temperature. Neglecting this period would underestimate the particle mass gain, whereas assuming the particle remains at the near-isothermal temperature from the beginning would overestimate the oxygen uptake. Therefore, the oxygen uptake during the initial non-isothermal heating stage was estimated separately.

The laser was switched off after approximately 0.41--0.42~s. Owing to the finite thermal response of the particle, a short period was required for the temperature to stabilize after laser shutoff. Based on the measured temperature histories, a near-isothermal state was established at approximately 0.5~s. Accordingly, the initial heating stage was defined as $0<t\leq0.5$~s.

Based on the measured temperature histories, the particle temperature increased from approximately 298~K at the onset of laser heating to approximately 1000~K at $t=0.26$~s and subsequently approached the near-isothermal temperature at approximately $t=0.5$~s. The temperature evolution during this period was approximated by

\begin{equation}
T_{\mathrm{p}}(t)
=
-2042.14
+
2340.14\exp(\alpha t),
\end{equation}

where

\begin{equation}
\alpha
=
\frac{1}{0.5}
\ln\left(
\frac{T_{\mathrm{p,iso}}+2042.14}
{2340.14}
\right),
\end{equation}

such that

\begin{equation}
T_{\mathrm{p}}(0)=298~\mathrm{K},
\qquad
T_{\mathrm{p}}(0.5)=T_{\mathrm{p,iso}},
\end{equation}

where $T_{\mathrm{p,iso}}$ is the experimentally measured near-isothermal particle temperature, corresponding to 1791 or 1830~K for the two investigated conditions. The resulting values of $\alpha$ are approximately 0.987 and 1.007~s$^{-1}$ for $T_{\mathrm{p,iso}}=1791$ and 1830~K, respectively.

The transient temperature history was then incorporated into the oxidation model to calculate the oxygen uptake during the initial heating stage. The corresponding particle mass gain and diameter evolution were determined as functions of time using the same mass and volume conservation relations as those employed for the near-isothermal stage. The relative amounts of FeO and Fe$_3$O$_4$ formed during this period were determined from the solid-state oxidation kinetics~\cite{mi2022quantitative}. The calculated mass gain and particle diameter at $t=0.5$~s were subsequently used as the initial values for the near-isothermal oxidation calculations.
\section{Particle diameter update during oxidation}

Because oxidation continuously changes the particle composition, the particle diameter was updated throughout the oxidation calculation.

A simplified sequential oxidation pathway was assumed,

\begin{equation}
\mathrm{Fe}
+\frac{x}{2}\mathrm{O_2}
\rightarrow
\mathrm{FeO}_x,
\end{equation}

followed by

\begin{equation}
\mathrm{FeO}_x
+\frac{y-x}{2}\mathrm{O_2}
\rightarrow
\mathrm{FeO}_y.
\end{equation}

The oxygen contents of the intermediate and final oxides at the near-isothermal temperatures were determined from the Fe--O phase diagram as \(x=1.03\) and \(y=1.34\), respectively~\cite{hidayat2015thermodynamic}. Since these values differ only slightly from the stoichiometric compositions of FeO and Fe$_3$O$_4$, the corresponding densities listed in Table~S1 were adopted for calculating the particle volume.

Assuming additive phase volumes, the particle volume was calculated as

\begin{equation}
V_p
=
\frac{m_{\rm Fe}}{\rho_{\rm Fe}}
+
\frac{m_{\rm FeO}}{\rho_{\rm FeO}}
+
\frac{m_{\rm Fe_3O_4}}{\rho_{\rm Fe_3O_4}},
\end{equation}

where \(m_i\) and \(\rho_i\) denote the mass and density of each phase, respectively.

The corresponding volume-equivalent spherical particle diameter was then calculated from

\begin{equation}
d_p
=
2
\left(
\frac{3V_p}{4\pi}
\right)^{1/3},
\end{equation}

which was updated iteratively as the particle composition evolved during oxidation.
\begin{table}[H]
\centering
\caption{Material properties used for particle diameter update in the oxidation model.}
\label{tab:S1_density}
\fontsize{8pt}{9pt}\selectfont
\setlength{\tabcolsep}{4pt}
\renewcommand{\arraystretch}{1.05}
\begin{tabular*}{\linewidth}{
@{\extracolsep{\fill}}
lll
@{\hspace{1.5em}}
lll
@{}
}
\toprule
\multicolumn{3}{c}{W-supported particle ($T_p=1791$ K)}
&
\multicolumn{3}{c}{Pt/Rh-supported particle ($T_p=1830$ K)}
\\
\cmidrule(lr){1-3}
\cmidrule(lr){4-6}
\textbf{Property} &
\textbf{Name} &
\textbf{Value} &
\textbf{Property} &
\textbf{Name} &
\textbf{Value}
\\
\midrule

$\rho_{\mathrm{Fe}}$
&
Density of Fe
&
7027 kg\,m$^{-3}$~\cite{kirshenbaum1962density}
&
$\rho_{\mathrm{Fe}}$
&
Density of Fe
&
6994 kg\,m$^{-3}$~\cite{kirshenbaum1962density}
\\

$\rho_{\mathrm{FeO}}$
&
Density of FeO
&
4350 kg\,m$^{-3}$~\cite{millot2009density}
&
$\rho_{\mathrm{FeO}}$
&
Density of FeO
&
4350 kg\,m$^{-3}$~\cite{millot2009density}
\\

$\rho_{\mathrm{Fe_3O_4}}$
&
Density of Fe$_3$O$_4$
&
4846 kg\,m$^{-3}$~\cite{beygelzimer2021generalized}
&
$\rho_{\mathrm{Fe_3O_4}}$
&
Density of Fe$_3$O$_4$
&
4837 kg\,m$^{-3}$~\cite{beygelzimer2021generalized}
\\

\bottomrule
\end{tabular*}
\end{table}

\section{Pt/Rh-supported particle experiments}

Experiments were conducted with iron particles supported by both W and Pt/Rh wires. During the analysis, the Pt/Rh support was found to interact with the iron particle and alter its subsequent oxidation behaviour. Therefore, only the W-supported particles were used for the quantitative validation of the oxidation model presented in the main manuscript. This section presents the temperature, particle diameter, mass gain, and cross-sectional measurements obtained for the Pt/Rh-supported particles and discusses the origin and influence of the observed support effect.

The particles were ignited using the procedure described in the main manuscript. The heating duration was \SI{0.42}{\second} for the Pt/Rh-supported particles.

\subsection{Model conditions}

The same external mass-transport-limited oxidation-rate model described in the main manuscript was evaluated for the Pt/Rh-supported particles. The particle temperature was taken from the measured near-isothermal plateau, and the gas properties were evaluated using Cantera at the film temperature. Table~\ref{tab:S1} summarizes the model inputs.

\begin{table}[htbp]
\centering
\caption{Model input parameters for the Pt/Rh-supported particles during the near-isothermal combustion stage.}
\label{tab:S1}
\small
\setlength{\tabcolsep}{8pt}
\begin{tabular}{lll}
\toprule
\textbf{Property} & \textbf{Name} & \textbf{Value}\\
\midrule
$d_{\mathrm{p},0}$ & Initial particle diameter & $1.24 \times 10^{-3}$ m\\
$T_{\mathrm{p}}$ & Particle temperature & 1830 K\\
$X_{\mathrm{O_2},\infty}$ & Bulk oxygen mole fraction & 33\%\\
$u$ & Gas velocity & \SI[per-mode=symbol]{0.133}{\meter\per\second}\\
\bottomrule
\end{tabular}
\end{table}

\subsection{Temperature and diameter evolution}

\begin{figure}[htbp]
\centering
\includegraphics[width=0.8\textwidth]{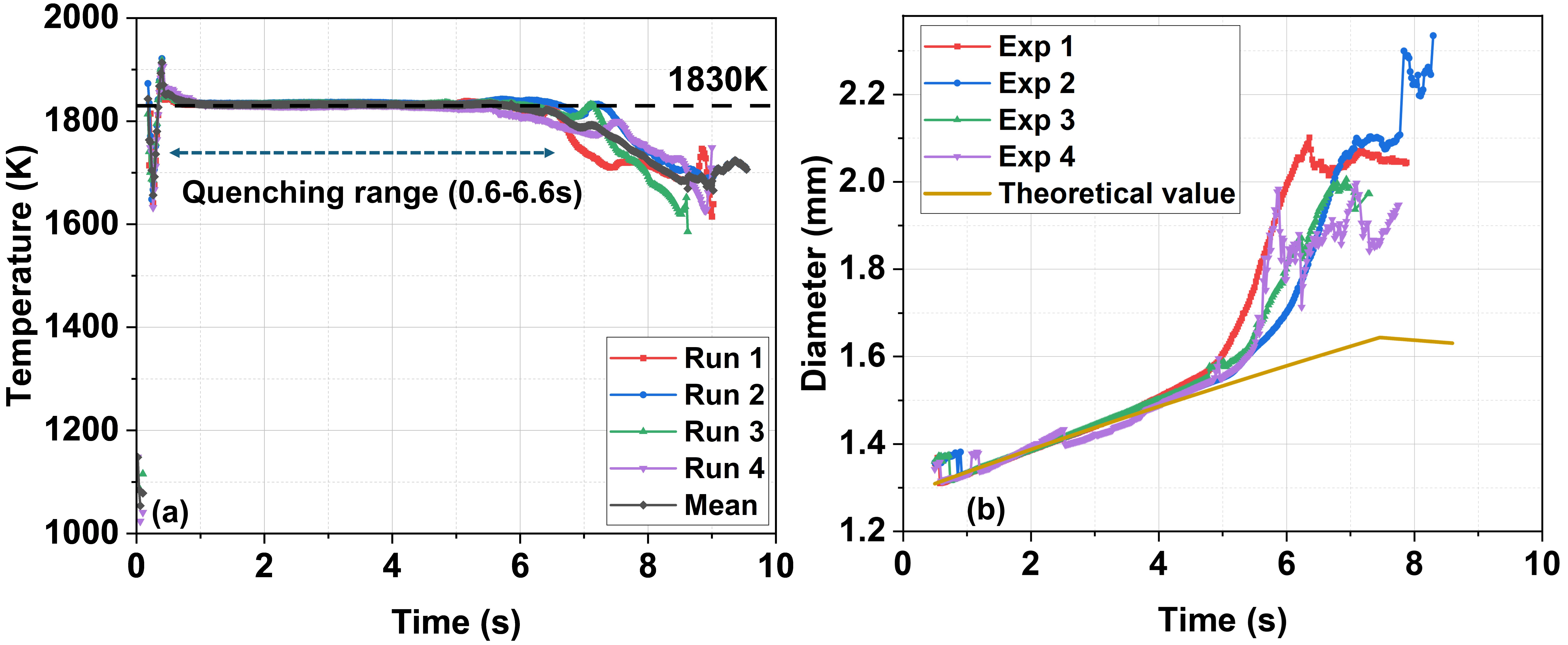}
\caption{Temperature and diameter evolution of Pt/Rh-supported particles during combustion. (a) Particle temperature histories measured in four repeated experiments. The black curve represents the mean temperature history, the black dashed line indicates the near-isothermal temperature (1830 K), and the blue dashed double-headed arrow marks the near-isothermal quenching period (0.6--6.6 s). (b) Corresponding particle diameter evolution. The yellow curve represents the model prediction.}
\label{fig:S1}
\end{figure}

Figure~\ref{fig:S1} shows the temperature histories and particle diameter evolution of Pt/Rh-supported particles. The particle temperature increases rapidly during laser heating and subsequently reaches a nearly constant value of approximately 1830 K, with good agreement among four repeated experiments. The blue dashed double-headed arrow marks the quenching window from 0.6 to \SI{6.6}{\second}. This near-isothermal stage is approximately \SI{2}{\second} shorter than that of the W-supported particles because cooling starts earlier.

The measured diameter evolution agrees well with the model before the onset of cooling, matching the behaviour observed for the W-supported particles during their near-isothermal stage. After cooling begins, the measured diameter increases more rapidly than predicted. This deviation is likely associated with particle cooling and the accompanying phase transformation, which are not included in the present model.

\subsection{Mass-gain measurements}

The oxidation progress was quantified from the particle mass gain measured at different quenching times. In total, 56 Pt/Rh-supported particles were analysed. At least three independent particles were analysed at each quenching condition, and each particle was weighed at least three times. The reported mass of each particle corresponds to the average of the repeated measurements, while the error bars represent the measurement accuracy of the analytical balance (\SI{0.1}{\milli\gram}). The small scatter among particles quenched under identical conditions indicates good measurement repeatability.

\begin{figure}[H]
\centering
\includegraphics[width=0.58\textwidth]{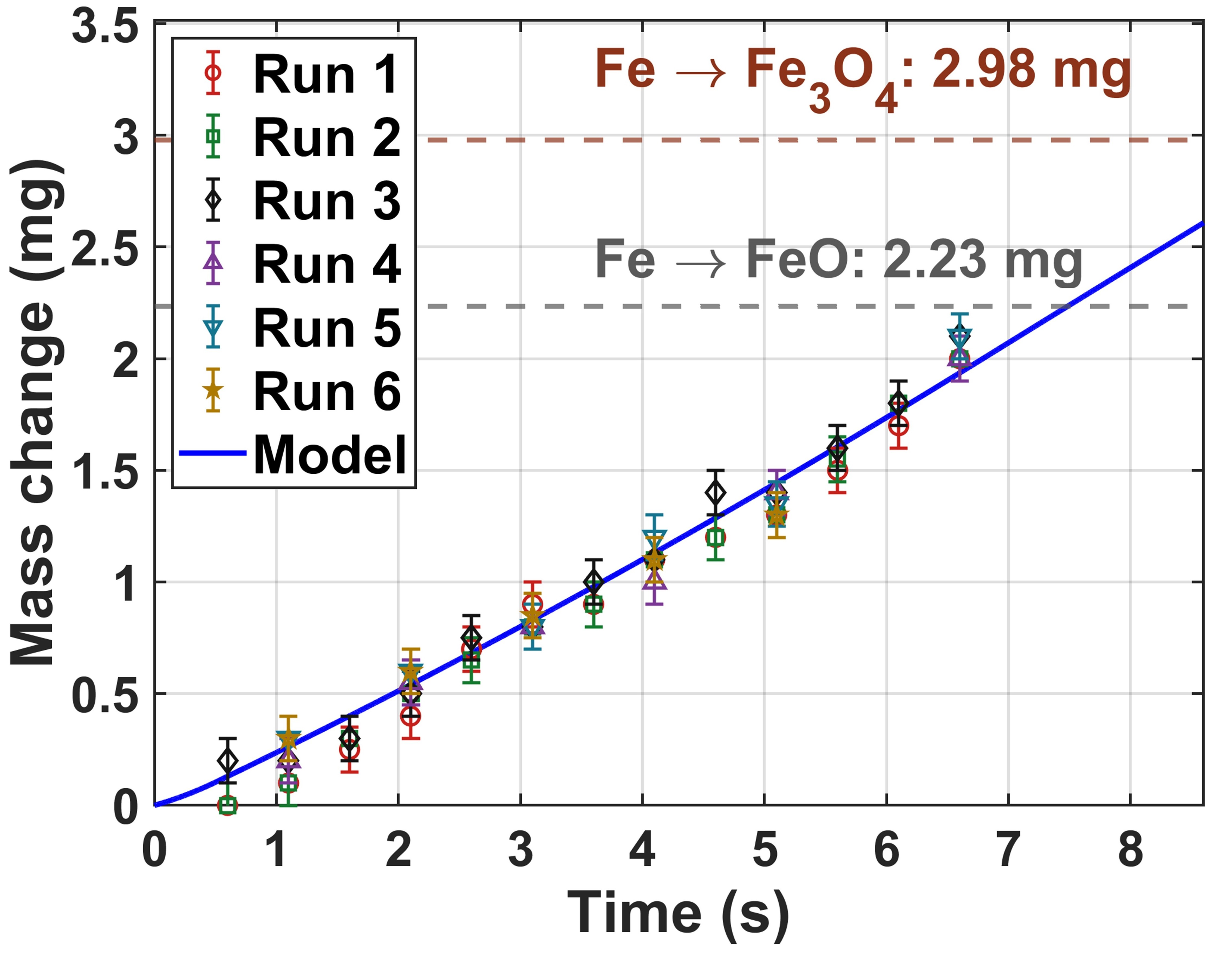}
\caption{Mass gain of Pt/Rh-supported particles during combustion. Each symbol represents an individual particle. At least three independent particles were analysed at each quenching time (\SI{0.5}{\second} intervals). The blue line shows the model prediction. Error bars indicate the measurement accuracy of the balance. The dashed lines indicate the theoretical mass gains corresponding to complete oxidation to FeO and Fe$_3$O$_4$.}
\label{fig:S2}
\end{figure}

Owing to the shorter near-isothermal stage, the nominal quenching interval was \SI{0.5}{\second}, giving effective quenching times from \SI{0.6}{\second} to \SI{6.6}{\second}. Figure~\ref{fig:S2} shows that the particle mass increases continuously with combustion time. The measured mass gain agrees well with the Stefan-flow-corrected external oxygen transport model throughout the investigated quenching interval, consistent with the W-supported results. At the final quenching time (\SI{6.6}{\second}), the measured mass gain remains below the stoichiometric mass gain corresponding to complete conversion of Fe to FeO, indicating that a metallic iron core remains at the end of the near-isothermal stage.

\subsection{Cross-sectional evolution and influence of the Pt/Rh support}

\begin{figure}[H]
\centering
\includegraphics[width=0.92\textwidth]{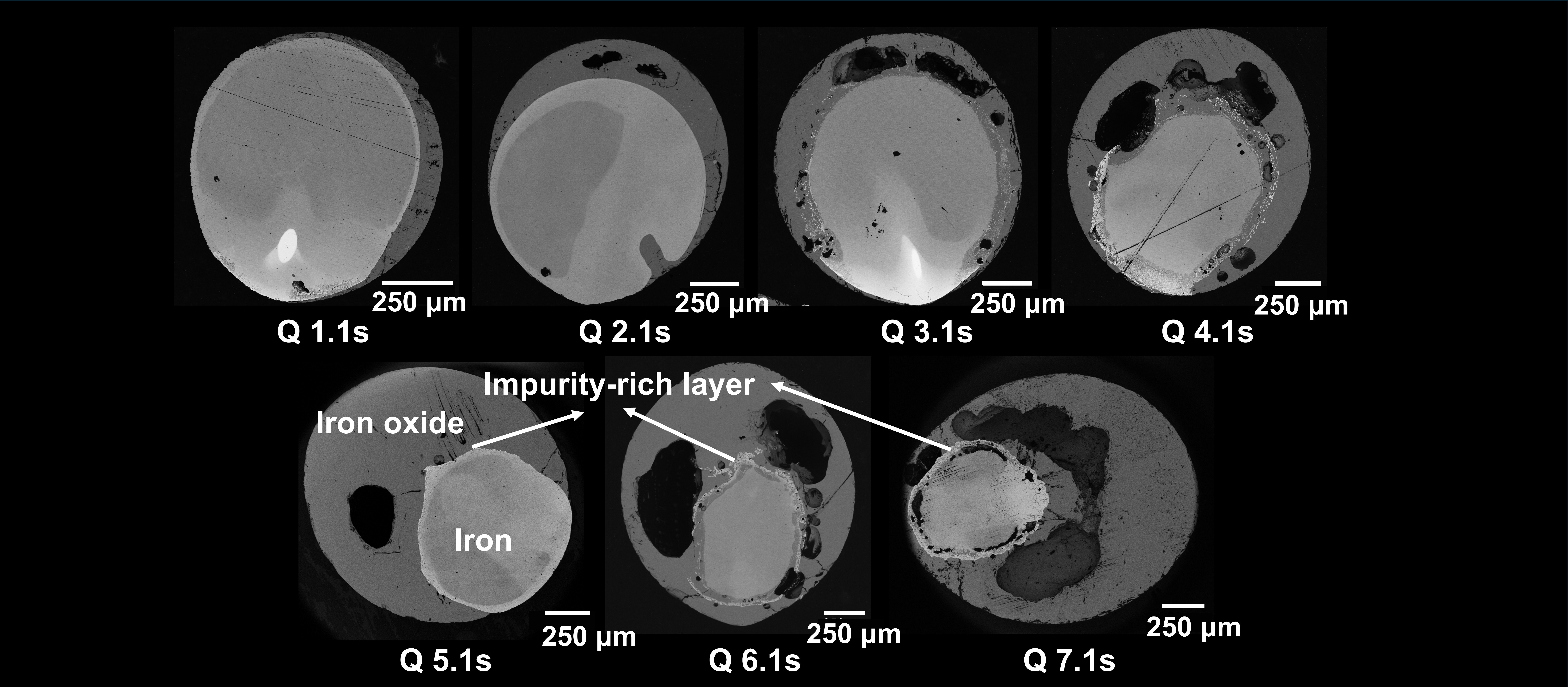}
\caption{Representative cross sections of quenched Pt/Rh-supported particles. Particles were quenched at the indicated times during combustion to reveal the evolution of the internal microstructure.}
\label{fig:S3}
\end{figure}

Figure~\ref{fig:S3} shows the microstructural evolution of Pt/Rh-supported iron particles. The metallic iron core gradually decreases in size while the oxide shell grows continuously during combustion, matching the core--shell oxidation behaviour observed for the W-supported particles. A metallic iron core remains at the end of the near-isothermal stage (approximately \SI{6.6}{\second}), consistent with the mass-gain measurements.

\begin{figure}[H]
\centering
\includegraphics[width=0.92\textwidth]{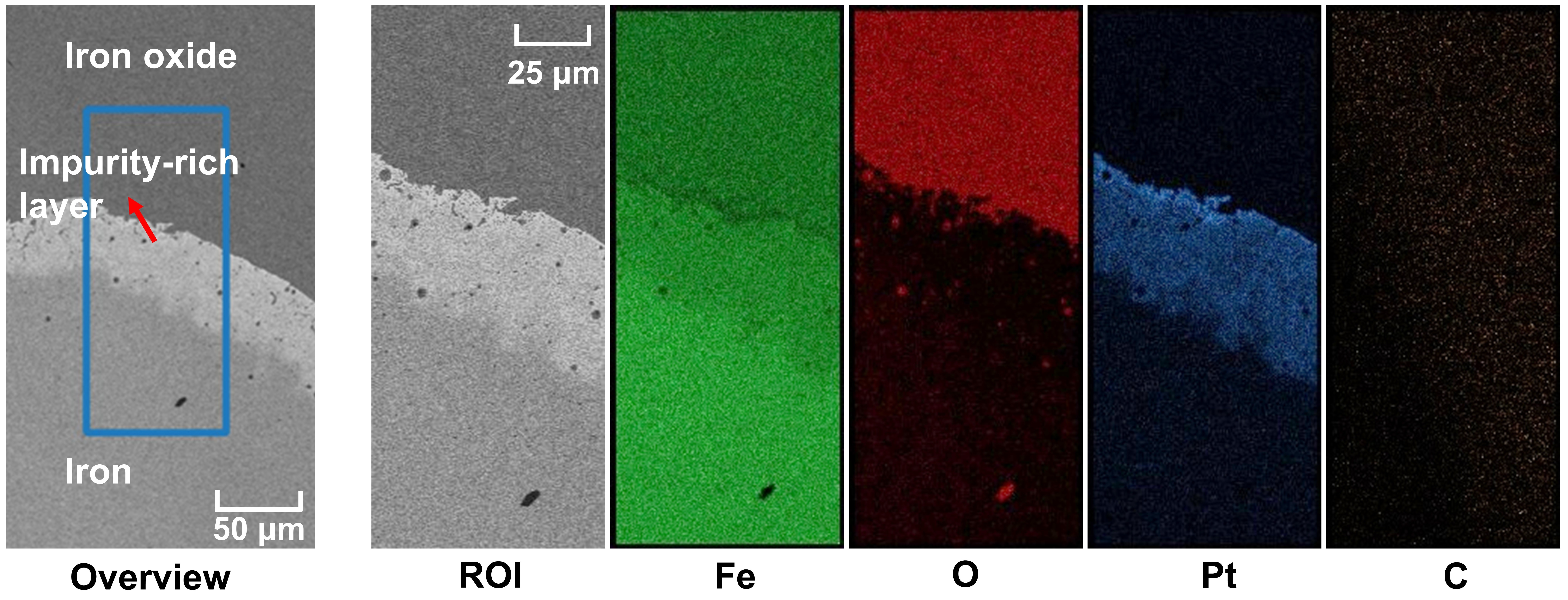}
\caption{Magnified SEM image of the impurity-rich layer identified in the cross section of a representative Pt/Rh-supported iron particle quenched at \SI{5.1}{\second}. The blue rectangle in the overview image marks the selected region of interest (ROI), and the corresponding EDS elemental maps of the ROI are shown. The EDS maps show that the impurity-rich layer is highly enriched in Pt and is located at the interface between the metallic iron core and the iron oxide shell.}
\label{fig:S4}
\end{figure}

A dense interfacial layer forms around the metallic iron core during the later stage of combustion. EDS elemental mapping was performed to determine its composition (Fig.~\ref{fig:S4}). The elemental maps include Fe, O, Pt, and C. The carbon signal originates mainly from the sample preparation process and is therefore not discussed further. Platinum is concentrated within the dense layer between the metallic iron core and the iron oxide shell, confirming that the layer is platinum-rich.

The formation of the Pt-rich interfacial layer can be explained by the thermodynamic behaviour of Pt in molten iron. During combustion, Pt partially dissolves into the molten iron particle~\cite{Kessel2001}. Because Pt has a much lower oxygen affinity than Fe, it remains predominantly metallic while Fe is continuously oxidized~\cite{Chaston1964}. Pt therefore becomes progressively enriched at the iron core/oxide shell interface as oxidation proceeds.
The Pt-rich interfacial layer may introduce additional resistance to oxygen transport across the iron core/oxide shell interface. This resistance may contribute to the earlier departure from the near-isothermal stage and the reduced late-stage oxidation rate of the Pt/Rh-supported particles. 

\section{Effect of tungsten incorporation into the oxide shell}

\begin{figure}[H]
\centering
\includegraphics[width=192pt]{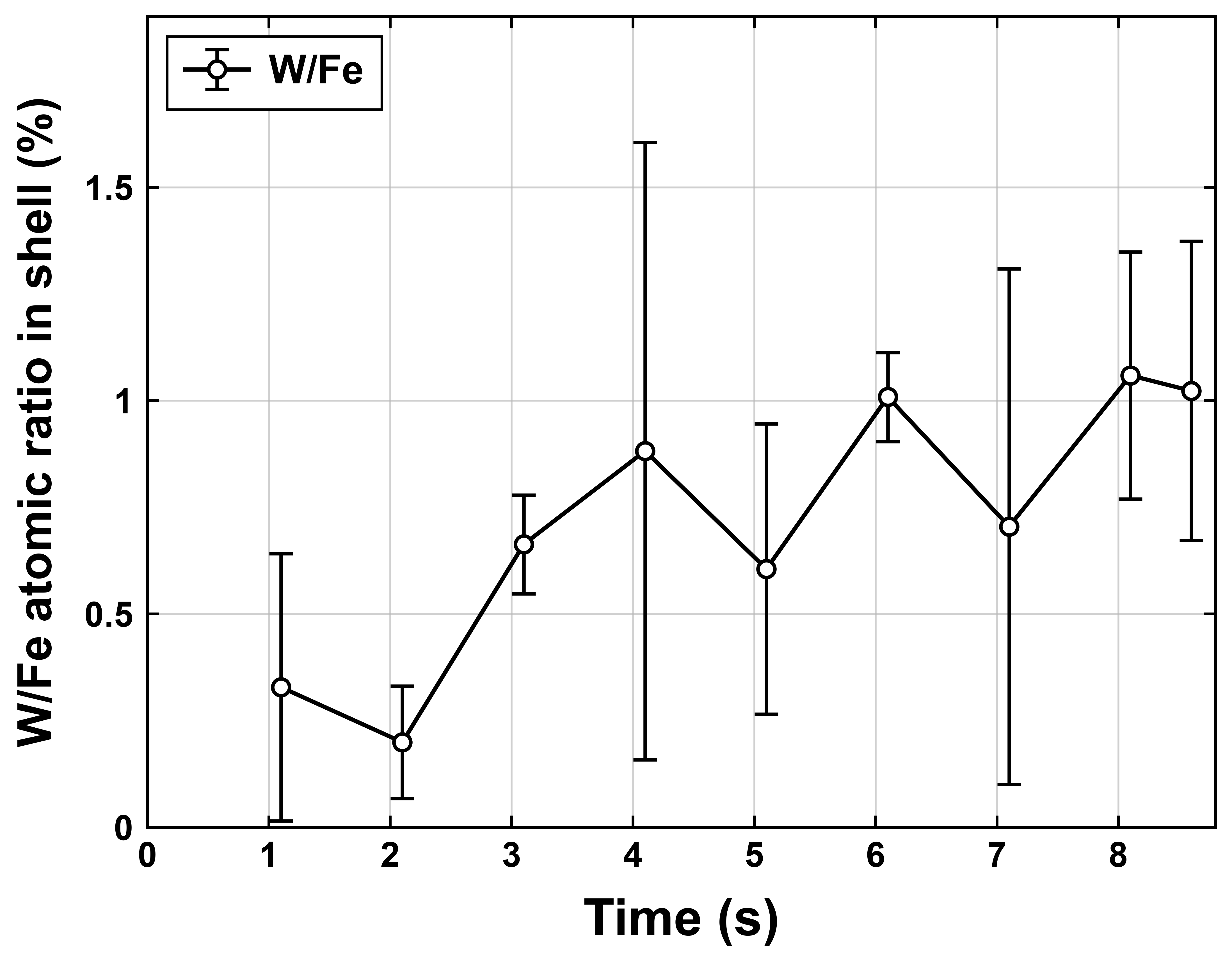}
\caption{\footnotesize  Evolution of the W/Fe atomic ratio measured in the oxide shell of W-supported particles during combustion. Error bars represent the standard deviation from repeated EDS measurements. The W/Fe atomic ratio remains below approximately 0.01 throughout combustion.}
\label{W}
\end{figure}

To evaluate whether oxidation of the tungsten support influences the measured particle mass gain, the tungsten concentration in the oxide shell was quantified by EDS at different combustion times. Figure~\ref{W} shows that the W/Fe atomic ratio in the oxide shell remained approximately 0.01 or lower throughout combustion.

For a conservative upper-bound estimate, all detected tungsten was assumed to be fully oxidized. Under this assumption, the oxygen associated with tungsten oxidation represents only a very small fraction of the total oxygen incorporated into the particle. Therefore, oxidation of the tungsten support has a negligible influence on the overall particle mass gain and was neglected in the oxidation model.

% ===== Added in response to Reviewer 1, comments 1 and 2 (marked in red) =====
\begingroup
\section{Validation of the pyrometric temperature measurement}
\label{sec:pyro_validation}

The particle temperatures in the main text were obtained from the G/R channel ratio. The selection of this ratio, its calibration with a NIST-certified tungsten ribbon lamp at \SI{2041}{\kelvin}, and the linearity of the camera response are described in Ref.~\cite{tian2026spatiotemporal}. To assess whether the measured temperature depends on the choice of channel pair, the B/R and B/G ratios, which are recorded simultaneously, were calibrated with the same lamp, using the mean instrument factor over ten lamp temperatures between \SI{1804}{\kelvin} and \SI{2915}{\kelvin}. Table~\ref{tab:pyro_calibration} compares the temperatures obtained from the three ratios with the lamp temperature. The root-mean-square error (RMSE) is \SI{4.8}{\kelvin} for G/R, \SI{5.1}{\kelvin} for B/R, and \SI{10.5}{\kelvin} for B/G.

\begin{table}[H]
\centering
\caption{Deviation of the temperature obtained from each channel ratio from the temperature of the tungsten ribbon lamp, $T_{\mathrm{lamp}}$.}
\label{tab:pyro_calibration}
\begin{tabular}{c r r r}
\toprule
$T_{\mathrm{lamp}}$ (K) & $\Delta T_{\mathrm{G/R}}$ (K) & $\Delta T_{\mathrm{B/R}}$ (K) & $\Delta T_{\mathrm{B/G}}$ (K) \\
\midrule
1804.4 & $+0.7$ & $+4.9$ & $+7.0$ \\
1922.1 & $-0.7$ & $-1.8$ & $-6.0$ \\
2041.1 & $0.0$ & $-0.2$ & $-3.4$ \\
2161.5 & $-6.7$ & $-5.5$ & $-7.5$ \\
2283.2 & $-4.1$ & $-3.4$ & $-6.2$ \\
2406.5 & $-5.8$ & $-7.5$ & $-13.1$ \\
2531.3 & $-3.8$ & $-0.4$ & $-0.8$ \\
2657.6 & $-3.7$ & $+2.3$ & $+4.3$ \\
2785.6 & $-8.1$ & $+5.6$ & $+15.3$ \\
2915.3 & $-6.3$ & $+10.0$ & $+22.0$ \\
\midrule
RMSE & $4.8$ & $5.1$ & $10.5$ \\
\bottomrule
\end{tabular}
\end{table}

Figure~\ref{fig:three_ratio} shows the temperature histories of the four W-supported particles evaluated from the three ratios. During the near-isothermal stage, the B/R- and B/G-based temperatures agree with the G/R-based temperature within \SI{2}{\kelvin} and \SI{8}{\kelvin} on average, respectively. The G/R ratio was retained because the blue signal is weak at these temperatures (30--40 counts, compared with more than 100 counts for the green and red channels), which gives the blue-based ratios a lower signal-to-noise ratio.

\begin{figure}[H]
\centering
\includegraphics[width=\textwidth]{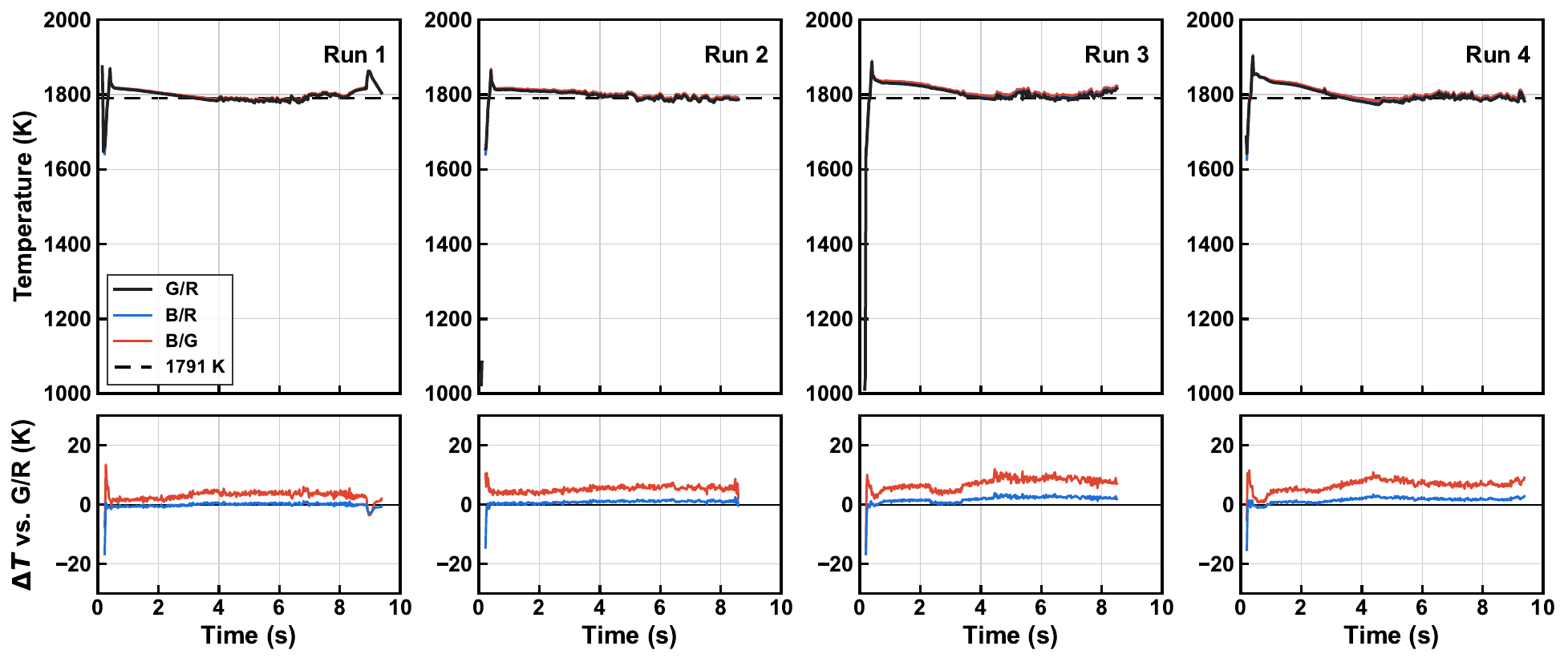}
\caption{\footnotesize Top: temperature histories of the four W-supported particles evaluated from the G/R, B/R, and B/G channel ratios. Bottom: deviations of the B/R- and B/G-based temperatures from the G/R-based temperature.}
\label{fig:three_ratio}
\end{figure}
\endgroup
% ===== End of addition for Reviewer 1, comments 1 and 2 =====

% ===== Added in response to Reviewer 2, comment 4 (marked in blue) =====
\begingroup
\section{Particle temperature history during quenching}
\label{sec:quench_history}

Figure~\ref{fig:quench_history} shows the temperature history of a particle quenched at an effective quench time of \SI{5.1}{\second}. The quench was triggered at \SI{5.0}{\second}, and the particle temperature starts to decrease \SI{0.1}{\second} later, which confirms the delay estimated from the gas transit time. The particle then cools at approximately \SI{460}{\kelvin\per\second}.

\begin{figure}[H]
\centering
\includegraphics[width=0.6\textwidth]{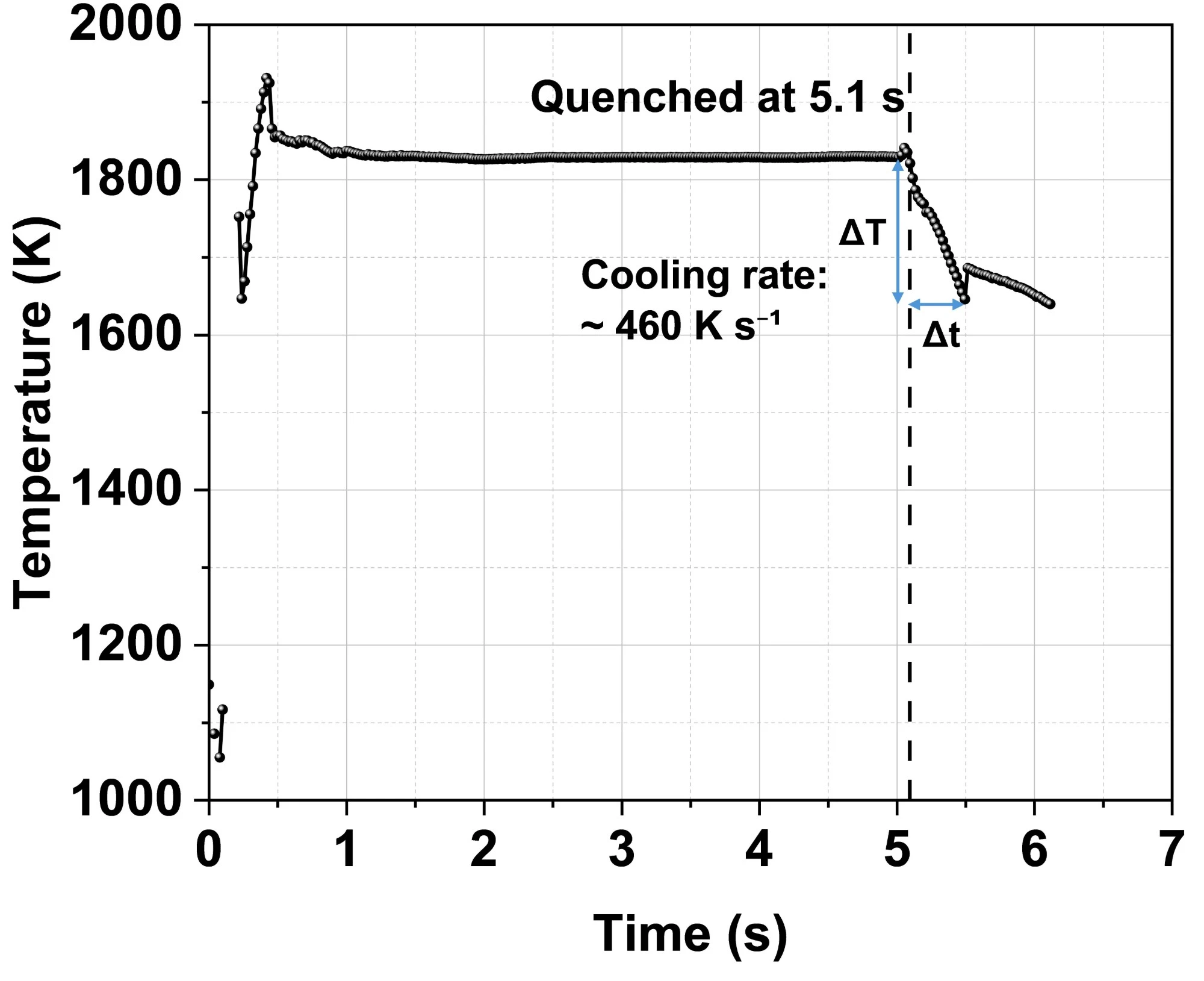}
\caption{\footnotesize Temperature history of a particle quenched at an effective quench time of \SI{5.1}{\second} (dashed line). The cooling rate after the arrival of the nitrogen stream is approximately \SI{460}{\kelvin\per\second}.}
\label{fig:quench_history}
\end{figure}
\endgroup
% ===== End of addition for Reviewer 2, comment 4 =====

% ===== Added in response to Reviewer 2, comments 2 and 12 (marked in blue) =====
\begingroup
\section{Natural convection and heat balance of the particle}
\label{sec:natural_convection}

\subsection{Buoyancy-driven natural convection}

During the combustion of a millimetre-sized iron particle, the particle is much hotter than the surrounding gas, so the gas heated in the boundary layer rises and induces a buoyancy-driven (thermal natural-convection) flow in addition to the forced flow. All quantities in this section are evaluated at $t=\SI{0.5}{\second}$, i.e., at the beginning of the near-isothermal stage, when the particle diameter is $d_{\mathrm{p}}=\SI{1.29}{\milli\meter}$. This value follows from the weighed iron mass of \SI{7.8}{\milli\gram} (diameter of \SI{1.24}{\milli\meter} at room temperature), the density of solid iron at $T_{\mathrm{p}}$, and the oxide formed during the heating stage. With $\mathrm{Gr}=g\beta\Delta T d_{\mathrm{p}}^{3}/\nu^{2}$ and $\mathrm{Re}=ud_{\mathrm{p}}/\nu$, the ratio of buoyancy to inertia is independent of the viscosity,
\begin{equation}
\frac{\mathrm{Gr}}{\mathrm{Re}^{2}}=\frac{g\beta\Delta T d_{\mathrm{p}}}{u^{2}}
=\frac{9.81\times(1/1044.5)\times 1493\times 1.29\times10^{-3}}{0.133^{2}}\approx 1.0,
\end{equation}
where $\beta=1/T_{\mathrm{f}}$ is the thermal expansion coefficient of the gas at the film temperature $T_{\mathrm{f}}=\SI{1044.5}{\kelvin}$, $\Delta T=T_{\mathrm{p}}-T_{\mathrm{g}}=\SI{1493}{\kelvin}$, and $u=\SI{0.133}{\meter\per\second}$. Natural convection is therefore comparable to forced convection. Its effect on the Sherwood number is nevertheless limited, because at $\mathrm{Re}=1.31$ the Fr\"ossling correlation gives $\mathrm{Sh}=2+0.63$, and only the convective part of 0.63 depends on the flow. For natural convection alone, the correlation for a sphere~\cite{churchill1983free}, applied to mass transfer with $\mathrm{Ra}=\mathrm{Gr}\,\mathrm{Sc}=1.4$, gives a convective part of 0.50. Because the forced flow is directed upward, the buoyancy-driven flow assists it. Combining the two convective parts with the correlation of Churchill for assisting forced and free convection~\cite{churchill1977comprehensive}, $(\mathrm{Sh}-2)^{3}=(\mathrm{Sh}_{\mathrm{F}}-2)^{3}+(\mathrm{Sh}_{\mathrm{N}}-2)^{3}$, where the subscripts F and N denote pure forced and pure natural convection, gives $\mathrm{Sh}=2.72$, i.e., about 3\% above the value used in the model. The Stefan-flow correction is a multiplicative factor on $\mathrm{Sh}$ and is not changed by this. When the combined Sherwood number is used throughout the model calculation, the predicted mass gain increases by about 4\% (at most \SI{0.1}{\milli\gram}). The conclusion that the oxidation rate follows the external oxygen transport limit is therefore not affected. This estimate is approximate, because the correlations assume small density differences (Boussinesq approximation), whereas the gas density here varies by a factor of about six across the boundary layer. As the correction is small and of limited accuracy, the forced-convection correlation is retained in the model.

\subsection{Heat balance of the particle}

Table~\ref{tab:heat_balance} gives an estimate of the heat balance of a W-supported particle at the same instant. The heat release was calculated from the predicted oxygen uptake rate and the reaction enthalpy of iron oxidation to FeO. Radiation was calculated with a total emissivity of 0.7 and convection with $\mathrm{Nu}=2.61$. Conduction through the wire was estimated from Fourier's law with a thermal conductivity of \SI{100}{\watt\per\meter\per\kelvin} and the temperature gradient along the wire obtained from the pyrometry images, in which the wire temperature decreases from \SI{1791}{\kelvin} at the particle to approximately \SI{1680}{\kelvin} at a distance of \SI{100}{\micro\meter}. The total heat loss of \SI{4.15}{\watt} agrees with the heat release of \SI{4.06}{\watt} within 3\%, i.e., heat release and heat loss are approximately balanced, which is consistent with the observed near-isothermal stage. The wire accounts for about a fifth of the heat loss, which is why the near-isothermal condition depends on the wire diameter. The wire term is the least certain, since it assumes one-dimensional steady conduction and a linear temperature profile. This loss affects the particle temperature only, and the oxidation model uses the measured temperature.

\begin{table}[H]
\centering
\caption{Estimated heat balance of a W-supported particle at $t=\SI{0.5}{\second}$ ($d_{\mathrm{p}}=\SI{1.29}{\milli\meter}$, $T_{\mathrm{p}}=\SI{1791}{\kelvin}$).}
\label{tab:heat_balance}
\begin{tabular}{ll}
\toprule
\textbf{Term} & \textbf{Value (W)}\\
\midrule
Heat release by oxidation & 4.06\\
Radiation & 2.13\\
Convection & 1.15\\
Conduction through the wire & 0.87\\
Total heat loss & 4.15\\
\bottomrule
\end{tabular}
\end{table}
\endgroup
% ===== End of addition for Reviewer 2, comments 2 and 12 =====

% ===== Added in response to Reviewer 1, comment 4 (marked in red) =====
\begingroup
\section{Dependence of the chemisorption resistance on particle size}
\label{sec:chemisorption}

In the two-layer description of Thijs et al.~\cite{thijs2023surface}, oxygen reaches the particle by continuum diffusion and is then absorbed at the surface with a mass accommodation coefficient, $\alpha_{\mathrm{m}}$, which is the fraction of the oxygen molecules hitting the surface that are absorbed. For a particle much larger than the mean free path of the gas, the thickness of the Knudsen layer can be neglected, and the two rates are
\begin{equation}
\dot{m}_{\mathrm{diff}}=2\pi R_{\mathrm{p}}\,\mathrm{Sh}_{\mathrm{Stefan}}D_{\mathrm{O_2}}\rho_{\mathrm{f}}\left(Y_{\infty}-Y_{\mathrm{s}}\right),
\qquad
\dot{m}_{\mathrm{abs}}=\alpha_{\mathrm{m}}\pi R_{\mathrm{p}}^{2}\,\bar{v}\,\rho_{\mathrm{s}}Y_{\mathrm{s}},
\label{eq:two_rates}
\end{equation}
where $R_{\mathrm{p}}$ is the particle radius, $Y_{\infty}$ and $Y_{\mathrm{s}}$ are the oxygen mass fractions in the bulk gas and at the particle surface, $\rho_{\mathrm{f}}$ and $\rho_{\mathrm{s}}$ are the gas densities at the film temperature, $T_{\mathrm{f}}$, and at the surface temperature, $T_{\mathrm{p}}$, and $\bar{v}=(8RT_{\mathrm{p}}/\pi W_{\mathrm{O_2}})^{1/2}$ is the mean molecular speed of oxygen. Under quasi-steady conditions, the two rates are equal, $\dot{m}_{\mathrm{diff}}=\dot{m}_{\mathrm{abs}}=\dot{m}_{\mathrm{O_2}}$. Eliminating $Y_{\mathrm{s}}$, with $\mathrm{Sh}_{\mathrm{Stefan}}$ and $\alpha_{\mathrm{m}}$ treated as constants, gives the oxygen uptake relative to its maximum, which is obtained for $Y_{\mathrm{s}}=0$. As both rates refer to the same particle surface, this ratio equals the ratio of the oxygen flux, $j_{\mathrm{O_2}}$, to the maximum external oxygen transport flux, $j_{\mathrm{O_2},\mathrm{ext}}^{\max}$, used in Section~4.1 of the main text:
\begin{equation}
\frac{j_{\mathrm{O_2}}}{j_{\mathrm{O_2},\mathrm{ext}}^{\max}}
=
\frac{1}{1+R_{1}/(\alpha_{\mathrm{m}}R_{\mathrm{p}})},
\qquad
R_{1}=\frac{2\,\mathrm{Sh}_{\mathrm{Stefan}}D_{\mathrm{O_2}}\rho_{\mathrm{f}}}{\bar{v}\rho_{\mathrm{s}}}.
\label{eq:chemisorption_SM}
\end{equation}
The length $R_{1}$ contains only the gas properties and the Sherwood number. The term $R_{1}/(\alpha_{\mathrm{m}}R_{\mathrm{p}})$ is the ratio of the chemisorption resistance to the diffusion resistance. For a given $\alpha_{\mathrm{m}}$, it is inversely proportional to the particle radius, so that the influence of chemisorption increases as the particle size decreases.

For the present conditions ($T_{\mathrm{p}}=\SI{1791}{\kelvin}$, $T_{\mathrm{f}}=\SI{1044.5}{\kelvin}$, $\bar{v}=\SI{1089}{\meter\per\second}$, $\rho_{\mathrm{f}}/\rho_{\mathrm{s}}=T_{\mathrm{p}}/T_{\mathrm{f}}=1.71$, $D_{\mathrm{O_2}}=\SI{1.67e-4}{\meter\squared\per\second}$, and $\mathrm{Sh}_{\mathrm{Stefan}}=3.19$), $R_{1}=\SI{1.7}{\micro\meter}$ and $R_{\mathrm{p}}/R_{1}\approx 380$. For a particle with a diameter of \SI{50}{\micro\meter} under the same gas conditions ($\mathrm{Sh}_{\mathrm{Stefan}}=2.58$, $R_{1}=\SI{1.4}{\micro\meter}$), $R_{\mathrm{p}}/R_{1}\approx 18$. For the same $\alpha_{\mathrm{m}}$, the ratio of the chemisorption resistance to the diffusion resistance is thus about 20 times larger for the \SI{50}{\micro\meter} particle than for the present particles.
\endgroup
% ===== End of addition for Reviewer 1, comment 4 =====

\bibliographystyle{cnf-num}
\bibliography{cnf-refs}